\PassOptionsToPackage{colorlinks=true, allcolors=blue}{hyperref}  \documentclass[a4paper,fleqn]{cas-dc}

\usepackage{float}
\usepackage{amsthm}
\usepackage{mdframed}
\usepackage{siunitx}
\usepackage{graphicx}
\usepackage{dsfont}
\usepackage[ruled,vlined,linesnumbered]{algorithm2e}
\DontPrintSemicolon
\usepackage{braket}

\usepackage{subcaption}  \usepackage{accents} \usepackage[numbers,sort&compress]{natbib}

\DeclareMathOperator{\Div}{\mathbf{div}}

\def\tsc#1{\csdef{#1}{\textsc{\lowercase{#1}}\xspace}}
\tsc{WGM}
\tsc{QE}

\begin{document}
\let\WriteBookmarks\relax
\def\floatpagepagefraction{1}
\def\textpagefraction{.001}

\shorttitle{PEPS-based FFT homogenization}

\shortauthors{S.H. Hauck et al.}

\title [mode = title]{Exploring PEPS as a Classical Tensor-Network Approach to FFT-Based Homogenization: Opportunities and Limitations}

\author[1, 2]{Sascha H. Hauck}[orcid=0009-0002-4800-0598]\cormark[1]
\ead{sascha.hannes.hauck@itwm.fraunhofer.de}

\author[1]{Matthias Kabel}
\author[2]{Nicolas R. Gauger}
\affiliation[1]{organization={Fraunhofer ITWM},
            addressline={Department of Flow and Material Simulation, Fraunhofer-Platz 1},
            city={Kaiserslautern},
postcode={67663},
            state={Rhineland Palatinate},
            country={Germany}}

\affiliation[2]{organization={University of Kaiserslautern-Landau (RPTU)},
            addressline={Chair for Scientific Computing, Paul-Ehrlich-Stra{\ss}e 34},
            city={Kaiserslautern},
postcode={67663},
            state={Rhineland Palatinate},
            country={Germany}}

\cortext[1]{Corresponding author}

\begin{abstract}
FFT-based computational homogenization computes the effective properties of heterogeneous materials directly from voxel images, but its memory requirements scale linearly with the number of voxels. Tensor trains (TTs) in the quantics format reduce this scaling to logarithmic in the resolution, provided their ranks remain bounded. This assumption breaks down for curved material interfaces, where the one-dimensional TT connectivity separates spatially adjacent voxels. We investigate whether projected entangled pair states (PEPS), whose connectivity reflects the underlying two- and three-dimensional geometry, can overcome this limitation. To this end, we formulate the homogenization scheme entirely in the quantics PEPS format, develop an optimization-based construction of the stiffness operator, and use alternating least squares (ALS) to carry out all operations required by the fixed-point iteration. The resulting solver reproduces the effective stiffness of the FFT-based solver at the tolerance of the fixed-point iteration. PEPS represent curved geometries with up to six times less memory than TTs with uniform ranks. However, rank-adaptive TTs recover this advantage. At the fit tolerance, PEPS are therefore not more memory-efficient than the best TT, and their iterations are up to almost four orders of magnitude slower than those of the TT-based solver. Only at moderate accuracies do PEPS require up to $37\,\%$ less memory for the solution fields, which makes them candidates for preconditioners and initial guesses. These results show that the richer connectivity of PEPS offers representational advantages, but that exploiting them efficiently remains challenging due to the lack of suitable construction algorithms, canonical forms, and computationally inexpensive contractions.
\end{abstract}


\maketitle

\newpage
\section{Introduction}

Over the last decades, tensor networks (TNs) have become an established numerical tool in a broad range of applications,
from quantum many-body physics~\cite{Orus2014,Montangere2018} and the classical simulation of quantum
computers~\cite{Tindall2024Eagle,Rudolph2026} to fluid dynamics~\cite{Gourianov2022,Kiffner2023,Peddinti2024,Kornev2023-arxiv},
plasma physics~\cite{Ye2022}, computational homogenization~\cite{Vondrejc2020,Hauck2025,Hauck2025TPU,Hauck2026Spectral}
and financial mathematics~\cite{Glau2020,Kastoryano2022,Sakurai2025,HauckTurkalj2026}.
The core idea is to decompose a high-order tensor $\mathcal{T}$ into a network of smaller, interconnected tensors, which
can drastically reduce the memory footprint and simultaneously improve the scaling with the problem size.

Among TNs, the tensor-train (TT) format~\cite{Oseledets2011}, known in physics as the matrix product state (MPS) representation~\cite{Orus2014}, is one of the most widely used formats due to its simplicity and mathematical guarantees. The TT-SVD algorithm approximates any given tensor by a quasi-optimal TT representation, while suboptimal TTs with increased ranks can be recompressed into a quasi-optimal form with prescribed accuracy~\cite{Oseledets2011}.
Combined with the quantics representation of discretized functions~\cite{Oseledets2010A,Khoromskij2011}, this yields algorithms whose computational cost scales logarithmically rather than linearly with the number of grid points.

\begin{figure}
    \centering
    \includegraphics[width=0.85\linewidth]{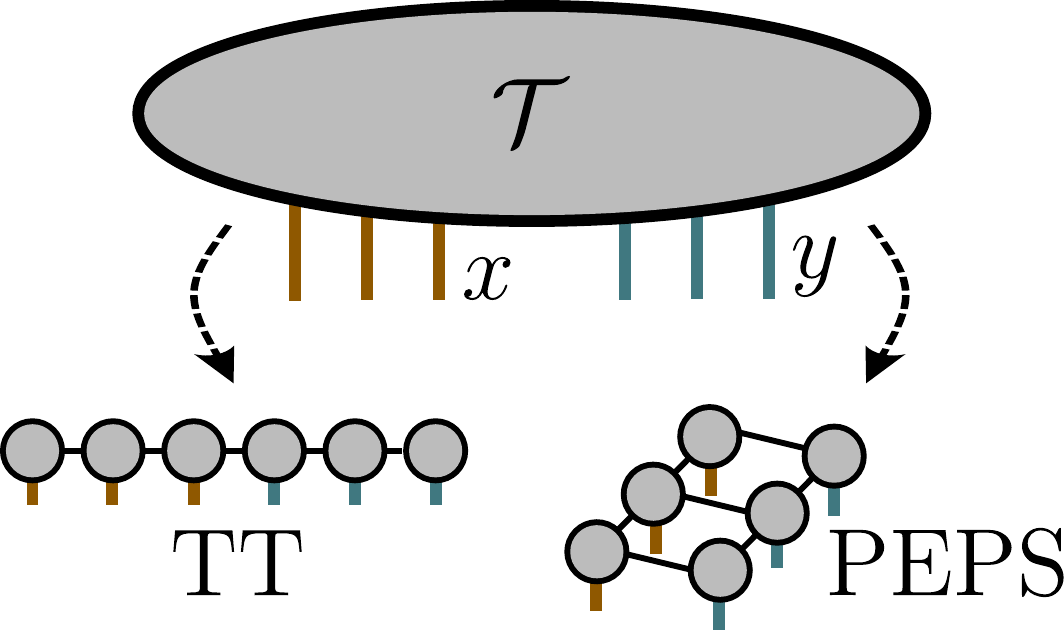}
    \caption{Diagrammatic representation of two different tensor-network formats, the TT and PEPS, both representing the same underlying high-order tensor $\mathcal{T}$. The binary indices associated with the $x$-coordinate are shown in dark orange, while those associated with the $y$-coordinate are shown in dark blue.}
    \label{fig:TNs}
\end{figure}

Projected entangled pair states (PEPS) generalize the simple TT to networks with two- and three-dimensional connectivity patterns~\cite{Verstraete2004,Orus2014,Cirac2021}, see Fig.~\ref{fig:TNs}.
Their lattice structure resembles the qubit layout of current quantum processors, which has enabled the reproduction of quantum experiments previously considered out of reach for classical methods~\cite{Tindall2024Eagle, Rudolph2026}.
For classical data, in contrast, PEPS have also been explored, for instance for data recovery in images~\cite{Huang2025}. To the best of our knowledge, however, quantics PEPS have not yet been applied to classical numerical algorithms or to the solution of partial differential equations.

In this work, we develop and investigate classical algorithms based on quantics PEPS. As test case we choose FFT-based computational homogenization~\cite{moulinec94,moulinec98,schneider21}, whose attainable resolution is limited by the memory of the full voxel fields and for which the TT format is known to struggle. Its TT counterpart, the SFFT-based homogenization~\cite{Hauck2025}, scales logarithmically with the number of voxels as long as the TT ranks remain bounded, which is the case for smooth material distributions and for sharp interfaces aligned with the coordinate axes~\cite{Khoromskij2011,Hauck2025}.
For sharp curved interfaces, however, the TT ranks grow exponentially with the discretization order~\cite{Hauck2025}. Each refinement adds new interface voxels and thus new row profiles that every cut of the chain has to resolve.
Whether the multidimensional connectivity of PEPS captures these correlations more efficiently is one of the central questions addressed in this work.

To this end, this paper pursues three goals.
First, we analyze the expressive power of different PEPS architectures for the geometries and solution fields of
homogenization problems, in the regime where the TT format performs poorly.
Second, we develop a PEPS-based homogenization algorithm, including the optimization-based construction of a PEPS from
a given high-order tensor and the PEPS operations required by the fixed-point iteration.
Third, we compare this algorithm with the FFT-based and the SFFT-based scheme in terms of accuracy, memory and runtime.
Together, these results allow us to identify the opportunities and the limitations of the PEPS format for this class
of classical problems, as well as their causes.
In short, we find that PEPS are expressive enough for this class of problems, but not yet efficient: the
two-dimensional connectivity represents the curved geometries more compactly than a TT with uniform rank,
but not more compactly than the rank-adaptive TT except at moderate accuracies, whereas the contractions and the optimization-based construction
make the PEPS-based scheme orders of magnitude slower than the TT- and FFT-based schemes.
We trace this gap to the lack of construction algorithms, canonical forms and cheap contractions for PEPS, which the TT format inherits from its chain structure.

The remainder of this paper is organized as follows.
Section~\ref{sec:tensor_networks} introduces the TT and PEPS formats, outlining their key properties and providing the foundation for the developments that follow.
Section~\ref{sec:fourier_homogenization} reviews FFT-based and SFFT-based computational homogenization, establishing the numerical context for the proposed approach.
Building on these foundations, Section~\ref{sec:peps_homogenization} develops the PEPS-based homogenization algorithm and presents the construction schemes and network architectures required for its implementation.
Section~\ref{sec:numerics} investigates the expressive power of PEPS compared to TT and assesses the performance of the resulting algorithm through numerical experiments.
Section~\ref{sec:opportunities_limitations} discusses the opportunities and limitations of incorporating PEPS into classical algorithms, before Section~\ref{sec:conclusions} summarizes the main findings and concludes the paper.

\section{Tensor Networks}
\label{sec:tensor_networks}

Tensor networks provide a versatile framework for representing and manipulating high-dimensional data~\cite{Fannes1992,Hackbusch2009,Hackbusch2015}. In the context of spatially continuous problems, their application requires an initial discretization of the underlying functions, which are then represented as high-order tensors. Consider, for example, a function $\mathcal{T}(x,y)$ defined on the two-dimensional domain $\Omega=[0,1]^2$.
Each coordinate is discretized using a binary representation,
\begin{align}
\label{eq:binary_discretization}
    x(i_1,\ldots,i_n)
    = \sum_{k=1}^{n} i_k 2^{-k},
    \qquad i_k \in \{0,1\},
\end{align}
where $(i_1,\ldots,i_n)$ denotes the binary representation of the discretized coordinate $x$ using $N=2^n$ discretization points.
Analogously, the coordinate $y$ is represented by the binary indices $(j_1,\ldots,j_n)$.
Evaluating $\mathcal{T}$ on the resulting grid yields the order-$2n$ tensor
\begin{align}
\label{eq:HOT}
    \mathcal{T}(x,y)
    &\approx
    \mathcal{T}\bigl[x(i_1,\ldots,i_n),y(j_1,\ldots,j_n)\bigr] \\
    &\equiv
    \mathcal{T}(i_1,\ldots,i_n,j_1,\ldots,j_n).
\end{align}
For a three-dimensional domain, the same procedure yields an order-$3n$ tensor.
These high-order tensors provide a common starting point for the TN formats considered in this work, which differ in how their tensor cores are arranged and interconnected.

In the following, we consider two TN formats, the TT and PEPS, illustrated in Fig.~\ref{fig:TNs}. While TT cores are arranged along a one-dimensional chain, PEPS follow a multidimensional lattice structure, allowing for richer interconnections between tensor cores. This increased connectivity comes at the cost of greater algorithmic complexity, but also provides additional flexibility in representing multidimensional data.

\subsection{Tensor Trains}
\label{subsec:tensor_trains}
The TT format represents a high-order tensor as a
chain of interconnected third-order tensors, referred to as TT
cores~\cite{Oseledets2011}.
For a tensor $\mathcal{T}$ of order
$n$, the representation is given by
\begin{align}
    \label{eq:tt_format}
    \mathcal{T}(i_1,\ldots,i_n)
    =
    A_1(i_1)\cdots A_n(i_n),
\end{align}
where $A_k(i_k)$ denotes the matrix obtained by fixing the physical
index $i_k$ of the $k$-th core.
Its dimensions are
$(r_{k-1}\times r_k)$, where $r_k$ denotes the $k$-th TT rank.
The boundary ranks satisfy $r_0=r_n=1$, ensuring that the
contraction yields a scalar for each combination of physical indices.
The TT ranks $r_k$ control the representational capacity of the format and determine its computational and storage costs. In this work, we consider two types of rank configurations: \textit{rank-adaptive TT}, in which each bond can have a different rank, and \textit{uniform-rank TT}, in which all bonds are assigned the same rank. Both configurations can be used to satisfy the same prescribed accuracy requirements.

\begin{figure*}
    \centering
    \includegraphics[width=0.75\linewidth]{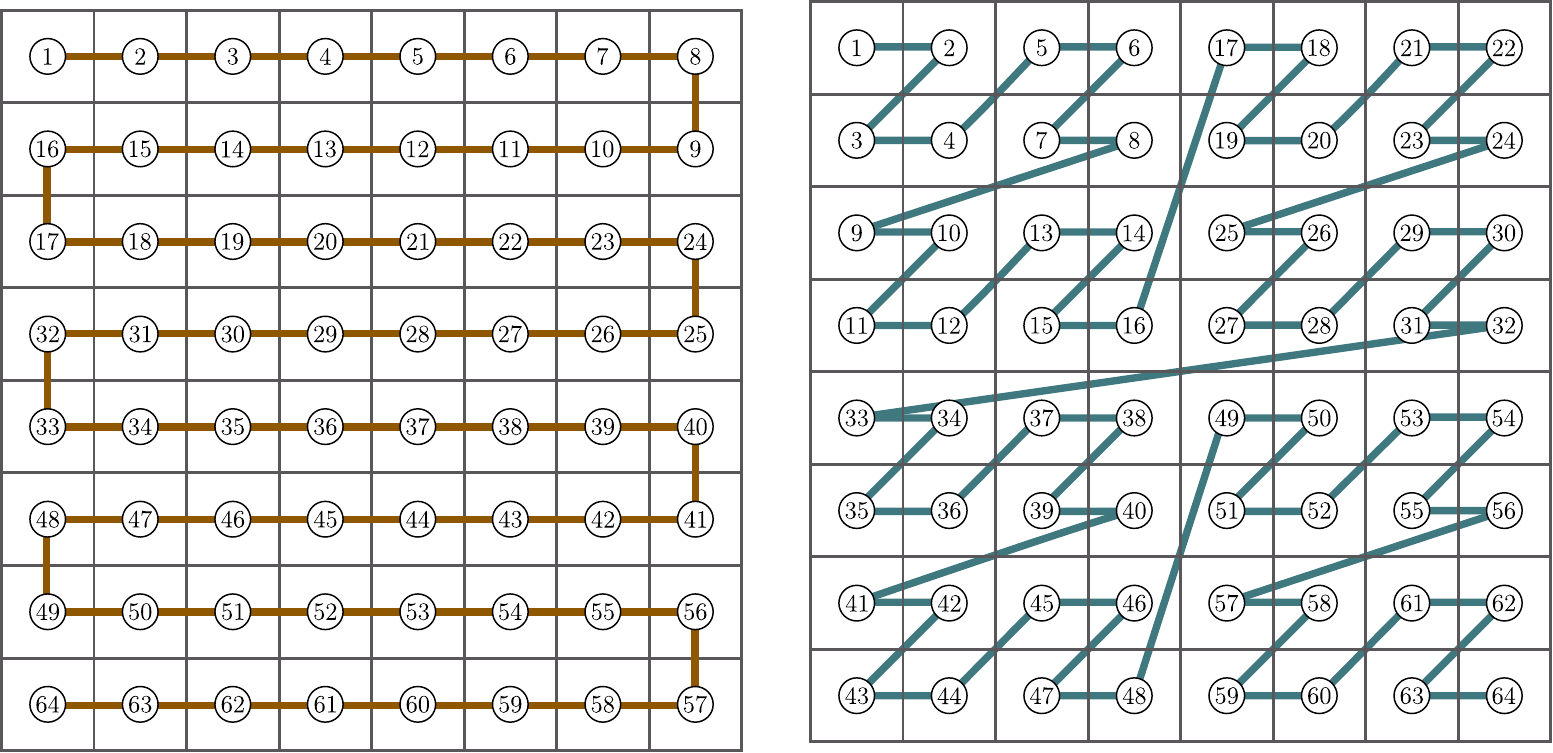}
     \caption{Comparison of the two considered orderings for a two-dimensional grid: standard ordering (left, dark orange) and Z-ordering (right, dark blue)~\cite{Abedi2026}.}
    \label{fig:ordering}
\end{figure*}

For the binary tensorization introduced through Eq.~\eqref{eq:binary_discretization}, each physical mode has dimension two, yielding the special class of quantics tensor train (QTT) representations~\cite{Oseledets2010A,Khoromskij2011}.
The ordering of these binary modes determines how the spatial information is mapped onto the TT chain.
For standard ordering, corresponding to a row-wise traversal of the grid, the modes are grouped by coordinate, such that we obtain
\begin{align*}
    \mathcal{T}\rightarrow \mathcal{T}(\underbrace{i_1,\ldots,i_n}_{x};\underbrace{j_1,\ldots,j_n}_{y}).
\end{align*}
Consequently, all correlations between the two spatial dimensions must be captured by the bond connecting the last $x$-core ($A_n(i_n)$) and the first $y$-core ($A_{n+1}(j_1)$).
In contrast, Z-ordering interleaves the binary digits of both coordinates,
\begin{align}
\label{eq:Zordering}
    \mathcal{T}\rightarrow \mathcal{T}(i_1,j_1;i_2,j_2;\ldots;i_n,j_n).
\end{align}
This yields a TT core sequence that alternates between the binary indices of the $x$- and $y$-coordinates. Figure~\ref{fig:ordering} illustrates how the two orderings differ in their local connectivity along the TT chain.
The choice of ordering can therefore strongly affect the TT ranks required to represent a multidimensional field at a given accuracy~\cite{Gourianov2022,Abedi2026}.

Linear operators are similarly represented as tensor-train operators (TTOs), consisting of interconnected cores,
each carrying an input and an output physical index~\cite{Oseledets2010A,Kazeev2012}.
For an operator
$\widehat{\mathcal{G}}$,
the representation reads
\begin{align*}
    \widehat{\mathcal{G}}(\{i_1, \tilde{i}_1\},\ldots,\{i_n, \tilde{i}_n\})
    =
    \widehat{B}_1(i_1,\tilde{i}_1)\cdots \widehat{B}_n(i_n,\tilde{i}_n),
\end{align*}
where $\tilde{i}_k$ and $i_k$ denote the input and output indices,
respectively.
The application of a TTO to a TT is performed by
contracting the input indices of the TTO cores with the
corresponding physical indices of the TT cores, as illustrated in Fig.~\ref{fig:TNO_TN_contraction}(a).
This yields a new
TT representation, whose rank will be the product of the constituent ranks of the contraction~\cite{Oseledets2011}.
Compression or rank-adaptive optimization is therefore required
to maintain computational efficiency.

In this work, the Alternating Minimal Energy (AMEn) method \cite{Dolgov2013} is employed for the iterative solution of problems in TT format.
It extends the alternating least-squares (ALS) scheme~\cite{Holtz2012}, which optimizes one core at a time, by considering a neighboring pair of cores and enriching the local spaces with the residual.
The resulting scheme exhibits rank adaptivity during the iterations and shows improved convergence properties in comparison to comparable methods.

\subsection{Projected Entangled Pair States}
\label{subsec:peps}

A projected entangled pair state is defined on a two-dimensional lattice by assigning a local tensor to each lattice site~\cite{Verstraete2004,Orus2014,Cirac2021}.
A bulk tensor is connected to its four neighboring tensors through virtual indices and carries one physical index.
Accordingly, a local PEPS tensor can be written as
\begin{align}
    \label{eq:peps_local_tensor}
    A^{[p,q]}(i_{p,q}; \boldsymbol{\alpha}_{p,q})
    \equiv
    A^{[p,q]}(i_{p,q};u_{p,q},d_{p,q},l_{p,q},r_{p,q}),
\end{align}
where \(i_{p,q}\) denotes the physical index associated with lattice site \((p,q)\), and \(\boldsymbol{\alpha}_{p,q}=(u_{p,q},d_{p,q}, l_{p,q},r_{p,q})\) collects the virtual indices connecting the tensor to its upper, lower, left, and right neighbors, respectively.
As neighboring cores are connected through their virtual indices, they impose the \textit{matching conditions},
\(d_{p,q}=u_{p+1,q}\) and \(r_{p,q}=l_{p,q+1}\).
Since efficient global compression methods for general PEPS remain challenging, a uniform virtual bond dimension \(r\) is often assumed for simplicity, although the bond dimensions may differ in general.

Here, PEPS are used to represent high-order tensors obtained by binary discretization of \(D\)-dimensional functions, as illustrated for \(D=2\) in Eq.~\eqref{eq:HOT}.
For \(N=2^n\) grid points per spatial dimension, each coordinate is encoded by \(n\) binary indices, yielding a quantics PEPS on an \((n\times D)\) lattice with a physical dimension \(d=2\) at each site.
The resulting network has a ladder-like structure, with \(n\) typically exceeding \(D\) and increasing with increased discretization, while \(D\) remains fixed.
This structure is exploited by the contraction algorithms developed below.

For finite PEPS, open boundary conditions are commonly used~\cite{Lubasch2014,Scheb2023}, with the virtual indices that point out of the lattice assigned dimension one. Alternatively, periodic boundary conditions can be imposed by connecting opposite boundaries. In two dimensions, boundary conditions can be specified independently along the horizontal and vertical directions, allowing for mixed configurations with open boundaries in one direction and periodic boundaries in the other. These different configurations can lead to distinct representational capabilities, as discussed in Section~\ref{subsec:influenceofpepsarchitectures}.

One of the fundamental operations needed in this work is the addition of PEPS.
To this end, consider two PEPS \(A\) and \(B\) on the same lattice, with uniform virtual bond dimensions \(r\) and \(r'\), respectively, and identical boundary structures. Their sum is represented by a PEPS with local tensors \(C^{[p,q]}\), obtained by embedding the virtual spaces of \(A\) and \(B\) into disjoint subspaces of an enlarged virtual space
\begin{align}
C^{[p,q]}(i_{p,q};\tilde{\boldsymbol{\alpha}})
=
\begin{cases}
A^{[p,q]}(i_{p,q};\tilde{\boldsymbol{\alpha}}),
& \tilde{\boldsymbol{\alpha}}\in\mathcal S_A^{[p,q]},\\
B^{[p,q]}(i_{p,q};\tilde{\boldsymbol{\alpha}}-r\boldsymbol{h}_{p,q}),
& \tilde{\boldsymbol{\alpha}}\in\mathcal S_B^{[p,q]},\\
0, & \text{otherwise},
\end{cases}
\label{eq:add_peps_tensors}
\end{align}
where \(\boldsymbol{h}_{p,q}\in\{0,1\}^4\) identifies the internal virtual bonds at site \((p,q)\), with \(h_{p,q,j}=1\) for a bond that connects two cores, including bonds across a periodic boundary, and \(h_{p,q,j}=0\) for an open boundary index of dimension one. The index sets are defined componentwise by
\[
\begin{aligned}
\mathcal S_A^{[p,q]} &=
\left\{\tilde{\boldsymbol{\alpha}}\in\mathbb N_+^4 \;\middle|\;
\begin{array}{ll}
1\leq\tilde{\alpha}_j\leq r, & h_{p,q,j}=1,\\
\tilde{\alpha}_j=1, & h_{p,q,j}=0
\end{array}
\right\},\\
\mathcal S_B^{[p,q]} &=
\left\{\tilde{\boldsymbol{\alpha}}\in\mathbb N_+^4 \;\middle|\;
\begin{array}{ll}
r+1\leq\tilde{\alpha}_j\leq r+r', & h_{p,q,j}=1,\\
\tilde{\alpha}_j=1, & h_{p,q,j}=0
\end{array}
\right\}.
\end{aligned}
\]
Every internal bond of the sum therefore has dimension \(r+r'\), while open boundary indices remain equal to one. Since all mixed blocks vanish, all bonds attached to a site must lie in the same range for a nonzero contribution.
As the lattice is connected, only configurations belonging entirely to either \(A\) or \(B\) contribute to the contraction. The resulting network therefore represents \(A+B\).
For example, at the upper-left corner of an open-boundary lattice, \(\boldsymbol{h}_{1,1}=(0,1,0,1)\) for the index ordering \(\boldsymbol{\alpha}_{p,q}=(u_{p,q},d_{p,q},l_{p,q},r_{p,q})\). For a lattice consisting of a single column, this construction reduces to the block-diagonal TT addition~\cite{Oseledets2011}.
A detailed proof is provided in Appendix~\ref{app:peps_addition}.

Subtraction is readily obtained by multiplying one core of the second PEPS by \((-1)\) before applying the same construction.
This changes the sign of the represented tensor without additional bond-dimension growth beyond that required for addition.

\begin{figure}
    \centering
    \includegraphics[width=\linewidth]{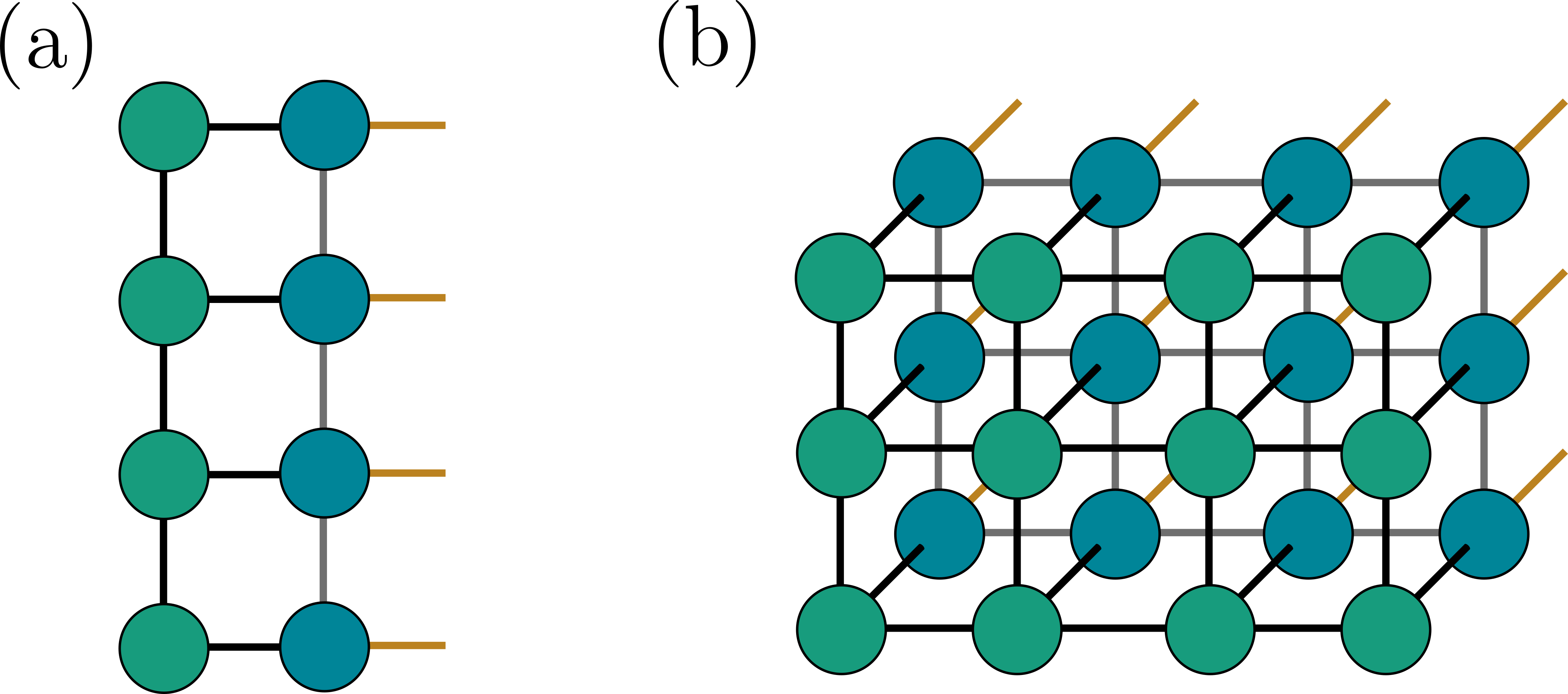}
    \caption{Diagrammatic representation of applying an operator (blue) to a state (green) in a general (a) TT and (b) PEPS format. The bonds connecting the operator cores are shown in gray, while the free indices are highlighted in orange.}
    \label{fig:TNO_TN_contraction}
\end{figure}

Analogously to the TTO introduced in Section~\ref{subsec:tensor_trains}, the PEPS representation can be extended to linear operators by introducing an additional physical index at each local tensor, corresponding to the input of the operator~\cite{Orus2014,Cirac2021}. The resulting projected entangled pair operator (PEPO) is defined locally as
\begin{align*}
    &\widehat{B}^{[p,q]}(i_{p,q},j_{p,q};\boldsymbol{\alpha}_{p,q})
    \\ &\quad\equiv
    \widehat{B}^{[p,q]}(i_{p,q},j_{p,q};u_{p,q},d_{p,q},l_{p,q},r_{p,q}),
\end{align*}
where \(i_{p,q}\) and \(j_{p,q}\) denote the output and input physical indices, respectively. Its contraction with a PEPS represents the application of the corresponding linear operator, as illustrated in Fig.~\ref{fig:TNO_TN_contraction}(b).
The bond dimension of the resulting PEPS along each edge is the product of the corresponding bond dimensions of the PEPO and the input PEPS, potentially leading to substantial bond-dimension growth.
This growth is more severe than for TTs, since every PEPS core carries four virtual bonds, so that the number of entries of a core grows with the fourth instead of the second power of the product of the bond dimensions.

Repeated application of the operations discussed so far can lead to substantial growth in the bond dimensions and thus increasing memory requirements and computational costs.
Rank adaptation is therefore essential to prevent rank explosion, either through local truncation or optimization-based approximation.
In TT-based applications, compression is commonly performed using sequential truncated singular value decompositions (TT-SVD)~\cite{Oseledets2011}. Since cutting a single bond separates the chain into two independent parts, local truncations yield a global approximation with rigorous error bounds.
For PEPS, the presence of loops prevents a single bond from separating the network into independent parts.
Consequently, the same truncation strategy and error guarantees do not directly extend to PEPS.
Local truncation, for instance by applying a truncated SVD to a suitably formed two-site tensor,
can reduce bond dimensions to a prescribed maximum, but does not generally guarantee a quasi-optimal global approximation.
The resulting approximation error depends on the correlations encoded in the network and may increase substantially if the prescribed bond dimensions are insufficient.

Alternatively, the application of a PEPO to a PEPS can be approximated using an optimization-based approach.
Given a PEPS \(x\) and a PEPO \(\widehat{B}\), the exact product \(\widehat{B}x\) generally has increased virtual bond dimensions and therefore requires subsequent local truncations.
Instead of explicitly forming this product and truncating it afterward, a PEPS \(y\) with prescribed bond dimensions is obtained directly by minimizing the approximation error
\begin{align}
    \label{eq:loss}
    L(y)
    =
    \left\|
        y - \widehat{B}x
    \right\|_\mathrm{F}^2.
\end{align}
The minimization is performed using an ALS scheme,
in which one local tensor is optimized at a time while all other tensors are held fixed.
Let $y'$ denote the PEPS $y$ with the tensor at site $(p,q)$ removed.
Minimizing the loss function~\eqref{eq:loss} with respect to the core $A^{[p,q]}$ yields the local equation
\begin{align}
\label{eq:als_local_system}
    \braket{y' | y'}A^{[p,q]} =
    \braket{y' | \widehat{B} x}.
\end{align}
This can readily be written as an effective local linear system
\begin{align*}
    \mathcal{N}A^{[p,q]} = b,
\end{align*}
where $\mathcal{N}=\braket{y'|y'}$ is the local norm network and $b=\braket{y'|\widehat{B}x}$ is the corresponding overlap with the target $\widehat{B}x$.
After solving this system, the updated core is inserted into $y$,
and the corresponding environment is recomputed.
The procedure is repeated by sweeping through the PEPS lattice until a prescribed convergence criterion with tolerance $\delta_{\mathcal{M}}$ is met. We denote the resulting PEPS of bond dimension $r$ by $\mathcal{M}_r[\widehat{B},x]$ and refer to it as the ALS mapping of $\widehat{B}x$.

The ALS-based optimization described above requires the effective environment of the core being updated.
This environment is obtained by contracting the PEPS norm network while leaving the corresponding local tensor open. Unlike the sequential contraction of a TT, contraction of a general PEPS is computationally challenging and is \(\#P\)-complete in general \cite{Schuch2007}. The construction of accurate environments is therefore a central computational challenge in PEPS-based algorithms.

Approximate contraction schemes can reduce the computational cost of environment construction, but their accuracy may be insufficient for strongly correlated PEPS.
Examples include belief propagation (BP)~\cite{Alkabetz2021,Tindall2023,Tindall2024Eagle}, loop-corrected BP based on loop series expansions~\cite{Evenbly2026}, and BP-gauged states whose contraction is refined by boundary MPS~\cite{Rudolph2026}.
Preliminary investigations indicated that such approximations did not provide sufficient accuracy for the problems considered here.
We therefore rely on exact environment contraction. The ladder-like structure of the PEPS considered in this work allows intermediate contraction results to be reused, reducing the computational cost.
The specific contraction strategy and the reuse of intermediate results are described in Section~\ref{sec:peps_homogenization}.

\section{Fourier-based Computational Homogenization}
\label{sec:fourier_homogenization}

Computational homogenization aims to determine the effective macroscopic mechanical response of heterogeneous materials from their microscopic structure. For linear elasticity, this response is characterized by the effective stiffness tensor $\mathbf{C}^\mathrm{eff}$, which relates the macroscopic stress $\boldsymbol{\sigma}^\mathrm{eff}$ to the prescribed macroscopic strain $\mathbf{E}$ according to
\begin{align}
\label{eq:macro_ss}
    \boldsymbol{\sigma}^\mathrm{eff}
    =
    \mathbf{C}^\mathrm{eff}\mathbf{E}.
\end{align}
Its computation typically requires solving a microscopic equilibrium problem on a representative volume element (RVE). Fourier-based methods are particularly attractive for this purpose, as they enable the efficient solution of periodic equilibrium problems on regular grids.

This work focuses on RVEs with sharp material interfaces, for which the stiffness field $\mathbf{C}(\mathbf{x})$ exhibits discontinuities across phase boundaries.
Such microstructures are common in heterogeneous engineering materials and are relevant to industrial applications~\cite{Andrae2013,Lucarini2022}.
The following sections review classical FFT-based computational homogenization and its TT-based extensions, highlighting their underlying principles and limitations.

\subsection{FFT-based Homogenization}

The FFT-based homogenization problem~\cite{moulinec94,moulinec98,schneider21} is formulated on a periodic RVE \(\mathcal{V}\). The local strain field is decomposed into a prescribed macroscopic strain \(\mathbf{E}\) and a periodic fluctuation, according to
\begin{align}
\label{eq:local_strain}
    \boldsymbol{\varepsilon}(\mathbf{x})
    =
    \mathbf{E}+\nabla^{\mathrm{S}}\mathbf{u}(\mathbf{x}),
\end{align}
where $\mathbf{u}(\mathbf{x})$ denotes the displacement fluctuation
and $\nabla^{\mathrm{S}}$ is the symmetric gradient operator.
In the absence of body forces, the corresponding local stress field must satisfy force equilibrium, expressed as
\begin{align}
\label{eq:force_eq}
    \Div\mathbf{\sigma(x)}
    &= \Div\left\{\mathbf{C(x)}\left[\mathbf{E} + \nabla^\mathrm{S}\mathbf{u(x)}\right]\right\}    \\
    &= 0.
    \nonumber
\end{align}

To solve this equilibrium problem efficiently, FFT-based homogenization reformulates it in terms of a Lippmann--Schwinger equation. This is achieved by introducing a homogeneous reference stiffness tensor $\mathbf{C}_0$ and its associated Green--Eshelby operator $\boldsymbol{\Gamma}_0$~\cite{brisard10,grimm21}, leading to the self-consistent relation
\begin{align}
\label{eq:lippmann_schwinger}
\boldsymbol{\varepsilon}(\mathbf{x})
=
\mathbf{E}
-
\left\{
\boldsymbol{\Gamma}_0 *
\left[
(\mathbf{C}-\mathbf{C}_0),
\boldsymbol{\varepsilon}
\right]
\right\}(\mathbf{x}),
\end{align}
where $*$ denotes convolution over the periodic RVE. Since the Green--Eshelby operator is known explicitly in Fourier space, this convolution can be evaluated efficiently as a pointwise multiplication. Consequently, the displacement fluctuation in Fourier space is obtained from
\begin{align}
\label{eq:green_conv_momentum}
\widehat{\nabla^{\mathrm{S}}\mathbf{u}}(\mathbf{q})
=
-\widehat{\boldsymbol{\Gamma}}_0(\mathbf{q})
\,\widehat{\boldsymbol{\tau}}(\mathbf{q}),
\end{align}
where
$\boldsymbol{\tau}(\mathbf{x})=
[\mathbf{C}(\mathbf{x})-\mathbf{C}_0]\,
\boldsymbol{\varepsilon}(\mathbf{x})$
denotes the polarization stress.

For numerical evaluation, the fields are discretized on a regular grid covering the RVE, and the governing equations are solved using the FFT algorithm, denoted by $\mathcal{F}[\cdot]$.
Throughout this work, the equations are discretized on the staggered grid~\cite{schneider2016}, which reduces the ringing artifacts of the original spectral discretization~\cite{moulinec94} at material interfaces.
The resulting strain field is obtained iteratively, alternating
between the evaluation of the polarization stress in physical space
and the application of the Green--Eshelby operator in Fourier space.
This leads to the FFT-based homogenization scheme shown in Algorithm~\ref{algo:fft}.

After convergence to a prescribed tolerance \(\delta_\mathrm{tol}\), the effective stiffness tensor \(\mathbf{C}^{\mathrm{eff}}\) is determined from the volume-averaged stress field,
\begin{align*}
    \boldsymbol{\sigma}^{\mathrm{eff}}
    =
    \frac{1}{|\mathcal{V}|}
    \int_{\mathcal{V}}
    \mathbf{C}(\mathbf{x})
    \boldsymbol{\varepsilon}(\mathbf{x})
    \,\mathrm{d}\mathbf{x},
\end{align*}
by successively setting each independent component of the macroscopic strain $\mathbf{E}$ to unity, while setting the remaining components to zero, and evaluating Eq.~\eqref{eq:macro_ss} column-wise.

\begin{algorithm}[t] \SetKwInOut{Input}{Input}
    \Input{Mean strain field $\varepsilon_0 = \mathbf{E}$}
    \While{not converged}{
        $\tau_m = (\mathbf{C} - \mathbf{C}_0)\varepsilon_m$\;

        $\hat{\tau}_m = \mathcal{F}\left[\tau_m\right]$\;

        $\hat{\varepsilon}_m = \hat{\Gamma}_0 \hat{\tau}_m$\;

        $\varepsilon_{m+1} = \mathbf{E} - \mathcal{F}^{-1}\left[\hat{\varepsilon}_m\right]$\;

        \If{$\left\|\frac{\varepsilon_{m+1} - \varepsilon_m}{\mathbf{E}}\right\|_{\mathrm{F}} < \delta_\mathrm{tol}$}{
            break\;
        }

        $m \leftarrow m + 1$\;
    }
    \Return{Local strain field $\varepsilon_{m+1}$}
    \caption{FFT-based homogenization algorithm}
    \label{algo:fft}
\end{algorithm}

For \(N\) grid points per dimension in a \(D\)-dimensional problem, the computational complexity of the FFT-based homogenization method is governed by the FFT operations, which scale as \(\mathcal{O}(N^D \log N)\), while the memory requirements scale as \(\mathcal{O}(N^D)\).

\subsection{TT-based Homogenization}
\label{subsec:tt_homogenization}

The TT-based homogenization method follows the classical FFT-based
scheme, but represents spatial fields and operators in the TT format
and replaces the conventional FFT with the superfast Fourier transform (SFFT). This enables
computations on compressed representations, with efficiency depending
on the TT ranks. A detailed derivation of the method is given
in~\cite{Hauck2025}.

The SFFT~\cite{Dolgov2012,Tyson2003} is a TTO representation of the quantum Fourier transform~\cite{Nielsen2010}, which applies the discrete Fourier transform directly to a field in TT format. For a fixed accuracy, its ranks remain bounded independently of the number of grid points~\cite{Chen2023}, such that the computational cost grows only logarithmically with the resolution. Unlike the FFT, the SFFT returns the Fourier modes in bit-reversed order, which must also be accounted for in Fourier-space operators such as the Green--Eshelby operator, as discussed below. For a $D$-dimensional problem, the one-dimensional SFFT $\widehat{\mathcal{S}}^{(l)}$ is applied along each spatial dimension $l$,
\begin{equation}
    \widehat{\mathcal{S}}_D
    =
    \bigotimes_{l=1}^{D}\widehat{\mathcal{S}}^{(l)},
    \label{eq:multidimensional_sfft}
\end{equation}
with the inverse transform denoted by $\widehat{\mathcal{S}}_D^{-1}$.

The discretized fields and operators are represented in QTT format, with $N=2^n$ grid points per spatial dimension. Besides their spatial dependence, these quantities also carry tensorial components, which are incorporated into the QTT representation through an additional \emph{control core}. This core encodes the independent tensor components (three in two dimensions and six in three dimensions). Spatially constant quantities, such as the macroscopic strain $\mathbf{E}$ and the reference stiffness $\mathbf{C}_0$, do not require a nontrivial spatial representation and are therefore incorporated using trivial rank-one spatial cores to maintain a consistent tensor structure.

Fourier-space operators, in particular the Green--Eshelby operator
$\hat{\Gamma}_0$, must follow the mode-ordering convention of the
SFFT.
In our implementation, this is
achieved by reversing the core order within each spatial dimension.
Furthermore, a direct contraction of the Green--Eshelby TTO with the
polarization field can cause substantial intermediate TT-rank growth.
We therefore employ the fast AMEn TTO--TT contraction scheme $\mathcal{A}[\cdot, \cdot]$, as discussed in Section~\ref{subsec:tensor_trains}, which limits rank growth and
reduces the need for costly subsequent compression, at the expense of
additional approximation error.

The resulting iterative scheme is summarized in
Algorithm~\ref{algo:sfft}. Its computational advantage depends on the
TT ranks remaining bounded or growing moderately with increasing
resolution.
For phase-constant RVEs this holds only for axis-aligned interfaces~\cite{Hauck2025}, which motivates the PEPS-based scheme of the next section.

\begin{algorithm}[t] \SetKwInOut{Input}{Input}
    \Input{Mean strain field $\varepsilon_0 = \mathbf{E}$}
    \While{not converged}{
        $\tau_m = (\mathbf{C} - \mathbf{C}_0)\varepsilon_m$\;

        $\hat{\tau}_m = \widehat{\mathcal{S}}_D[\tau_m]$\;

        $\hat{\varepsilon}_m = \mathcal{A}\left[\hat{\Gamma}_0, \hat{\tau}_m\right]$\;

        $\varepsilon_{m+1} = \mathbf{E} - \widehat{\mathcal{S}}^{-1}_D[\hat{\varepsilon}_m]$\;

        \If{$\left\|\frac{\varepsilon_{m+1} - \varepsilon_m}{\mathbf{E}}\right\|_{\mathrm{F}} < \delta_\mathrm{tol}$}{
            break\;
        }

        $m \leftarrow m + 1$\;
    }
    $\varepsilon = \mathrm{Contract}(\varepsilon_{m+1})$\;
    \Return{Local strain field $\varepsilon$}
    \caption{SFFT-based homogenization algorithm}
    \label{algo:sfft}
\end{algorithm}

\section{PEPS-based Homogenization}
\label{sec:peps_homogenization}

\begin{figure*}[pos=t]
\centering
\includegraphics[width=\linewidth]{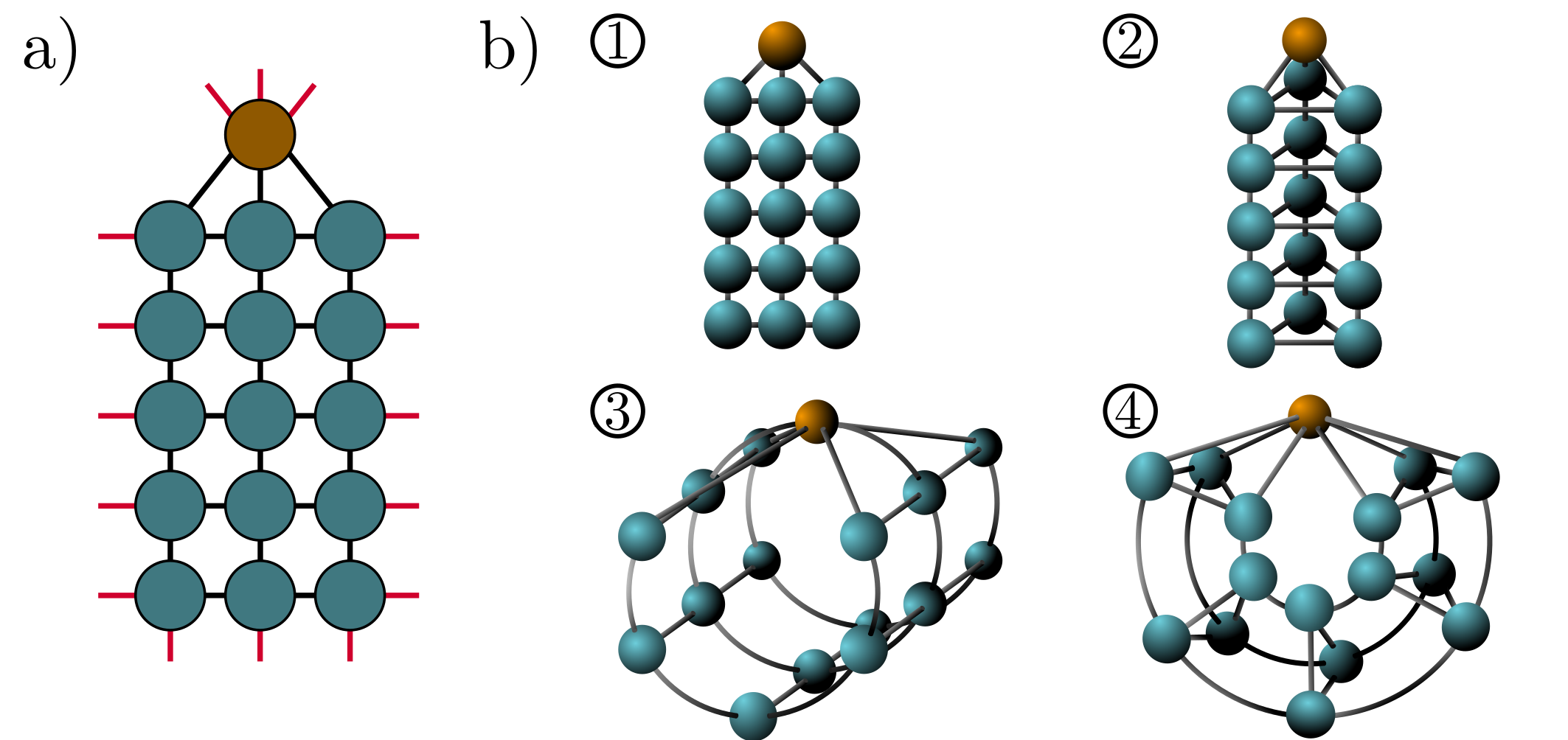}
\caption{Finite PEPS architectures with different boundary configurations. (a) General PEPS architecture, with fixed bonds indicated by black lines and boundary bonds, which can be either open or periodic, indicated in red. (b) Explicit three-dimensional configurations: (1) flat, (2) tower, (3) cylinder, and (4) ring. The numbers in parentheses correspond to the circled labels in the figure.
The physical bonds of the individual cores are omitted for clarity.}
\label{fig:peps_architectures}
\end{figure*}

We formulate the homogenization scheme using finite PEPS defined on a
two-dimensional lattice. The network is constructed such that its $n$ rows correspond to the resolution levels, while its $D$ columns represent the spatial dimensions of the problem.
To represent the tensorial components of the underlying fields and
operators, we introduce an additional control core, analogous to the
one used in the TT-based formulation in Section~\ref{subsec:tt_homogenization}, which is connected to the first core of each column, see Fig.~\ref{fig:peps_architectures}(a).
This yields a controlled PEPS representation for states and
a corresponding controlled PEPO representation for operators.
In the following, we refer to these representations simply as PEPS
and PEPO, respectively.

The lattice can be closed by periodic bonds in the horizontal direction, in the vertical direction, or in both, which yields four architectures, illustrated in Fig.~\ref{fig:peps_architectures}. The \textit{flat} architecture has open boundary conditions in all directions. The \textit{tower} architecture is periodic in the horizontal and open in the vertical direction, whereas the \textit{cylinder} architecture exhibits the opposite configuration. Finally, the \textit{ring} architecture is periodic in both directions, resulting in a fully closed PEPS topology. For the two-dimensional problems, we employ the flat architecture, since with only two columns a horizontal periodic bond would merely duplicate the existing bond between them. For the three-dimensional problems, all four architectures are considered.

All TN operations are implemented in Python on top of the TN library
quimb~\cite{gray2018}, which provides the PEPS and PEPO data structures as well as the contraction of
the networks.

\subsection{Optimization-based PEPO Generation}
\label{subsec:opt_pepo}

The local stiffness field $\mathbf{C}(\mathbf{x})$ is the central input of the scheme. Since the PEPS format does not admit a general decomposition procedure analogous to the TT-SVD, its PEPO is obtained by fitting a PEPS to the reference tensor. This approach applies to any given tensor and is used for all geometries.

The fit is restricted to the architectures in Fig.~\ref{fig:peps_architectures},
assuming a fixed virtual bond dimension \(r\) across all bonds.
This simplification is necessary to avoid the combinatorial complexity arising from testing different combinations of bond dimensions between cores.
The optimization problem is formulated as \begin{align}
    \boldsymbol{\theta}^{*}
    =
    \underset{\boldsymbol{\theta}\in\mathcal{P}_{\mathcal{G},r}}
    {\operatorname{arg\,min}}
    \;
    \mathcal{L}(\boldsymbol{\theta}),\qquad
    \mathcal{L}(\boldsymbol{\theta})
    =
    \frac{
    \left\|
    C-\widehat{C}(\boldsymbol{\theta})
    \right\|_{\mathrm{F}}^2
    }{
    \left\|
    C \right\|_{\mathrm{F}}^2},
    \label{eq:peps_geometry_optimization}
\end{align}
where $\mathcal{P}_{\mathcal{G},r}$ denotes the PEPS manifold associated with
architecture $\mathcal{G}$ with constant bond dimension $r$, and
$\widehat{C}(\boldsymbol{\theta})$ is the PEPS with parameters $\boldsymbol{\theta}$, which approximates the high-order tensor $C$ obtained by the binary discretization of $\mathbf{C}(\mathbf{x})$, cf.\ Eq.~\eqref{eq:HOT}.
The optimization is performed until a prescribed target tolerance \(\delta_\mathcal{L}\) is reached.

To limit the memory footprint when evaluating Eq.~\eqref{eq:peps_geometry_optimization}, the physical indices are partitioned into fixed and free index sets. For each assignment of the fixed indices, the network is contracted over the free indices and compared with the corresponding slice of \(C\). The resulting loss and gradient are obtained by summing over all chunks and are equivalent to those obtained from a contraction of the full network. The chunk size is chosen such that each individual chunk fits into the available memory, thereby enabling computations on high-order tensors that would otherwise exceed the available memory capacity.

\paragraph{ALS optimization}
The PEPS cores are initialized with independent standard normal entries, and the resulting PEPS is normalized to unit Frobenius norm to improve numerical stability during optimization. The PEPS is then refined through ALS sweeps, in which each core is updated once by solving the local least-squares problem~\eqref{eq:als_local_system}, while keeping all remaining cores fixed. ALS typically reduces the loss rapidly during the initial sweeps, but its convergence subsequently slows down. Therefore, the ALS stage is terminated when the loss decreases by less than \(5\,\%\) over three consecutive sweeps or when the maximum number of 1000 sweeps is reached. If the target tolerance \(\delta_\mathcal{L}\) is reached during ALS, the gradient-based refinement stage is skipped.

\paragraph{Gradient-based refinement}
The ALS result is subsequently refined using the quasi-Newton method L-BFGS-B~\cite{byrd1995},
with gradients obtained through automatic differentiation using JAX~\cite{jax2018}. The standard stopping criteria of L-BFGS-B, based on the projected gradient and the relative change in the loss, are assigned sufficiently stringent tolerances to prevent premature termination before the target tolerance \(\delta_{\mathcal{L}}\) is reached. Instead, the optimization is terminated when either (i) the target \(\mathcal{L}\leq\delta_{\mathcal{L}}\) is reached or (ii) the loss history indicates that the target is unlikely to be attainable with the current bond dimension.

For the latter, let $\boldsymbol{\theta}^{(k)}$ denote the parameters at the $k$-th evaluation of the loss
during the gradient-based stage and $\mathcal{L}(k)\equiv\mathcal{L}(\boldsymbol{\theta}^{(k)})$ the corresponding loss.
The loss history is modeled as $\mathcal{L}(k)\approx\mathcal{L}_\infty+a\,k^{-p}$, where $a,p>0$ are constants. The asymptotic loss $\mathcal{L}_\infty$ is then estimated using Aitken's $\Delta^2$ extrapolation~\cite{aitken1926}, applied to the loss values at iterations $k/4$, $k/2$, and $k$, as follows
\begin{align}
    \mathcal{L}_\infty
    \approx
    \mathcal{L}(k)-\frac{\left[\mathcal{L}(k)-\mathcal{L}\left(k/2\right)\right]^{2}}
    {\mathcal{L}(k)-2\mathcal{L}\left(k/2\right)+\mathcal{L}\left(k/4\right)}.
\label{eq:aitken_floor}
\end{align}
This estimate is used as a practical indicator of the attainable accuracy at the current bond dimension. If \(\mathcal{L}_\infty\) exceeds the target by a prescribed safety factor over several consecutive checks, the current bond dimension is considered insufficient. As an additional safeguard, the optimization is terminated if the extrapolated time required to reach \(\delta_{\mathcal{L}}\), based on the current rate of loss reduction, exceeds a prescribed time budget. In the generation runs of this work, both criteria terminated a comparable number of fits.
Further details on the stopping criteria and a comparison of the combined ALS warm start and L-BFGS-B refinement with alternative continuation strategies are provided in Appendix~\ref{app:peps_generation}.

\paragraph{Bond-dimension search}
If the target is not reached, the bond dimension is increased by one and the optimization is restarted
from a new random PEPS. The smallest bond dimension for which the fit succeeds is reported as the bond
dimension of the geometry at the given order. Since the required bond dimension does not decrease with
the resolution, the search at order $(n+1)$ starts from the bond dimension found at order $n$, beginning
with $r=2$ at the coarsest order. The complete procedure is summarized in
Algorithm~\ref{alg:peps_generation}.

\begin{algorithm}[t]
    \SetKwInOut{Input}{Input}
    \Input{Discretized stiffness tensor $C$, architecture $\mathcal{G}$, tolerance $\delta_{\mathcal{L}}$, initial bond dimension $r$}
    \While{true}{
        $\boldsymbol{\theta} \leftarrow$ normalized random PEPS in $\mathcal{P}_{\mathcal{G},r}$\;

        \Repeat{$\mathcal{L}(\boldsymbol{\theta})\leq\delta_{\mathcal{L}}$ \textnormal{or ALS stagnates}}{
            Update all cores of $\boldsymbol{\theta}$ by one ALS sweep, Eq.~\eqref{eq:als_local_system}\;
        }

        \If{$\mathcal{L}(\boldsymbol{\theta})>\delta_{\mathcal{L}}$}{
            Refine $\boldsymbol{\theta}$ by L-BFGS-B until $\mathcal{L}(\boldsymbol{\theta})\leq\delta_{\mathcal{L}}$, until $\mathcal{L}_\infty$ indicates that the target is unreachable, or until the time budget is exceeded\;
        }

        \If{$\mathcal{L}(\boldsymbol{\theta})\leq\delta_{\mathcal{L}}$}{
            break\;
        }

        $r \leftarrow r+1$\;
    }
    \Return{Stiffness PEPO $\widehat{C}(\boldsymbol{\theta})$ and bond dimension $r$}
    \caption{Optimization-based generation of the stiffness PEPO}
    \label{alg:peps_generation}
\end{algorithm}

\subsection{TT-enhanced PEPO Construction}
\label{subsec:tt_pepo}

If an efficient TTO representation of an operator already exists, a better alternative to the fit of Section~\ref{subsec:opt_pepo} is available.
In this case the corresponding PEPO can then be constructed directly by exploiting the systematic structure of the TTO format. This is the case for the SFFT and the Green--Eshelby operator. For the latter, the fit is not only slower but also fails to identify a low-rank PEPS representation, so that the bond dimensions increase substantially. We therefore use the TTO-based construction for all operators of the algorithm except the stiffness PEPO.

\begin{figure*}[pos=t]
\centering
\includegraphics[width=\linewidth]{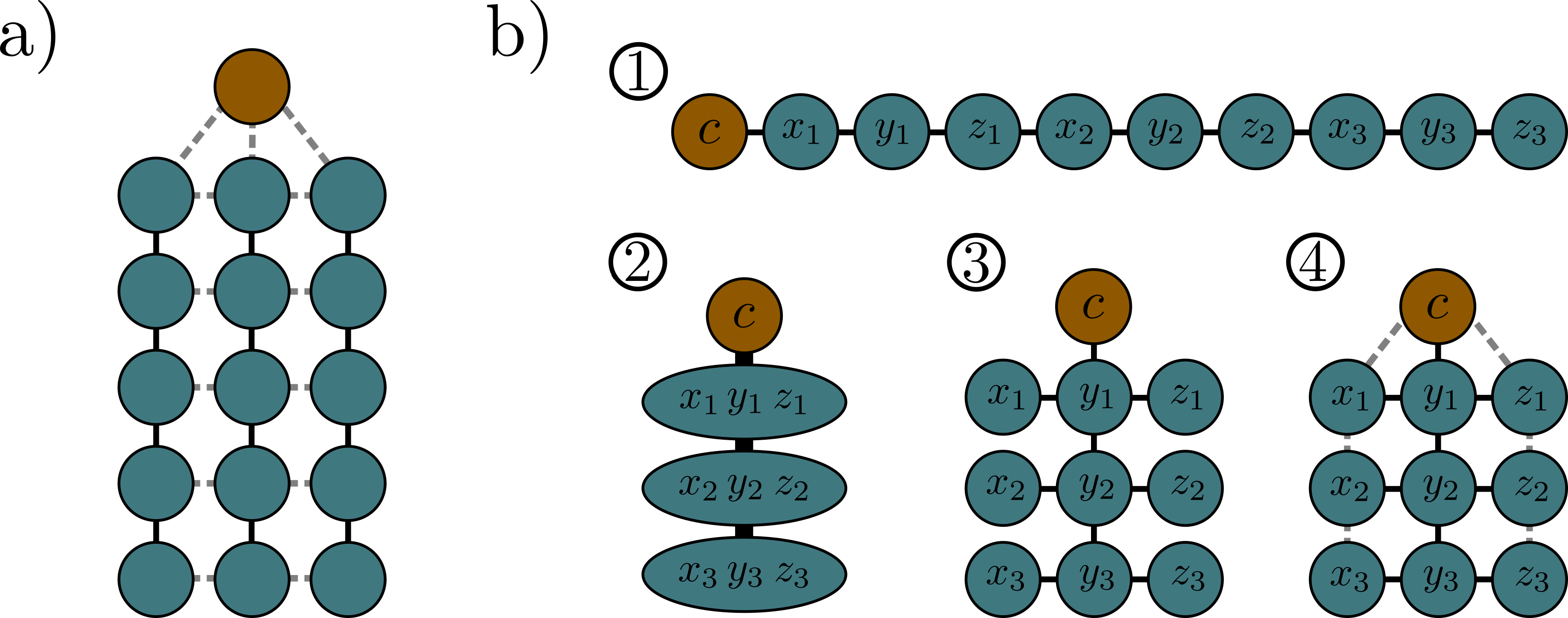}
\caption{(a) Construction of the SFFT-PEPO from three SFFT-TTOs connected through trivial bonds of dimension one. The actual connections are indicated by black lines, whereas the trivial bonds introduced to match the required TN format are represented by dashed gray lines. (b) Construction of the Green--Eshelby PEPO. Starting from the Green--Eshelby TTO in Z-ordering (step 1), the cores at each level are contracted in groups of three to obtain the intermediate representation (step 2). Subsequently, the $x$- and $z$-contributions of each core are separated from the central $y$-contribution and represented by their respective cores, yielding the characteristic fishbone structure (step 3). Finally, trivial bonds are introduced to complete the PEPO connectivity, resulting in the final fishbone-generated PEPO (step 4).
The physical bonds of the individual cores are omitted for clarity.}
\label{fig:pepos}
\end{figure*}

The SFFT-PEPO is obtained directly from the existing one-dimensional SFFT-TTOs $\widehat{\mathcal{S}}^{(l)}$. The SFFT-TTO of the $l$-th spatial dimension forms the $l$-th column of the PEPS
\begin{align*}
    \widehat{\mathcal{S}}^{[k,l]}(i_{k,l},j_{k,l};u,d,1,1)
    &=
    \widehat{\mathcal{S}}_k^{(l)}(i_{k,l},j_{k,l};u,d),
\end{align*}
where $u \in \{1,\ldots,r_{k-1}\}$ and $d \in \{1,\ldots,r_k\}$ denote the upper and lower virtual indices, respectively.
These indices correspond to the TT ranks $r_{k-1}$ and $r_k$ and are independent of the column index.
All bonds connecting different dimensions are assigned a trivial bond dimension of one, as indicated by fixing the corresponding left and right virtual indices to one. The same approach is applied to the control core, which represents a generalized identity operator and is connected to the first core of each column through bonds of trivial dimension.
This construction is illustrated in Fig.~\ref{fig:pepos}(a). The inverse operation can be obtained analogously.

The Green--Eshelby operator can similarly be constructed using a simplified approach. Figure~\ref{fig:pepos}(b) illustrates the complete construction, where in step (1) the procedure starts from the $Z$-ordered representation of the underlying Green--Eshelby TTO for a three-dimensional problem, as defined in Eq.~\eqref{eq:Zordering}.
At each resolution level, the cores corresponding to the three spatial dimensions are contracted into a single core, shown as step (2). More specifically, starting with the first $x$-core, every three consecutive cores are contracted to form a new resolution-level $xyz$-core. The resulting TTO therefore has a length of $(n+1)$ cores.
Denoting the resulting resolution level core at level $k$ by $\widehat{\mathcal{G}}_k$, its combined physical index is reshaped into separate binary indices corresponding to the three spatial dimensions, with each dimension carrying an incoming and an outgoing index
\begin{align*}
    \widehat{\mathcal{G}}_k
    \in
    \mathbb{C}^{r_{k-1}\times 2^6\times r_k}
    \quad\longrightarrow\quad
    \widetilde{\mathcal{G}}_k
    \in
    \mathbb{C}^{2^2\times r_{k-1}\times 2^2\times r_k\times2^2}.
\end{align*}
The resolution level cores are subsequently factorized to separate their spatial dimensions, such that the $y$-cores form the fully connected backbone of the resulting PEPS, as illustrated in step (3). This is achieved through successive SVDs of the corresponding $x$- and $z$-unfoldings of $\widetilde{\mathcal{G}}_k$. The resulting $x$- and $z$-cores are attached to their respective $y$-cores at each level, while the $y$-cores remain connected across adjacent resolution levels.
Finally, to obtain the full PEPS format, we introduce trivial bonds of dimension one between the \(x\)- and \(z\)-cores, as well as their trivial connections to the control core in step (4). Due to its characteristic architecture, we refer to this construction as the {fishbone-generated PEPO}. The same procedure can be readily applied to the two-dimensional case.

Since the Fourier transformation introduced by the SFFT is already incorporated into the Green--Eshelby TTO, no additional modifications of the PEPS construction are required to account for the mode ordering of the SFFT.

The fishbone generation is only viable due to the sub-exponential rank growth of the Green--Eshelby TTO.
For operators such as the stiffness operator representing circular inclusions, however, this approach would be detrimental, as the memory requirements would still grow exponentially, thereby outweighing any potential computational benefits, which is why its PEPO is fitted as described in Section~\ref{subsec:opt_pepo}.

The PEPS representing the mean strain \(\mathbf{E}\) (and thus the initial local strain \(\varepsilon_0\)) can readily be constructed by setting up a dummy PEPS with generalized identity cores and rank-one virtual bonds. Only the control core needs to be adjusted to represent the corresponding initial component, as these quantities are constant across the discretized domain.

\subsection{PEPS-based Algorithm}
\label{subsec:peps_algorithm}

With all operators and operands available in PEPS format, the fixed-point iteration of Algorithm~\ref{algo:sfft} can now be transferred to the PEPS format. The main difference lies in the operator applications. Applying a PEPO to a PEPS multiplies the bond dimensions, and the resulting PEPS cannot be recompressed with error control as in the TT format. We therefore replace every operator application by the ALS mapping $\mathcal{M}_r[\widehat{B},x]$ of Section~\ref{subsec:peps}, which, like the AMEn contraction $\mathcal{A}$ in Algorithm~\ref{algo:sfft}, avoids the explicit high-rank product, but directly optimizes a PEPS of prescribed bond dimension $r$.
Each mapping starts from an initial PEPS. For the first iteration of the homogenization algorithm, normalized random PEPS are used as initial guesses, while subsequent iterations are initialized with the output of the preceding ALS sweep. This warm-start strategy is expected to accelerate convergence, as successive iterates become increasingly similar.

\begin{figure}
    \centering
    \includegraphics[width=0.75\linewidth]{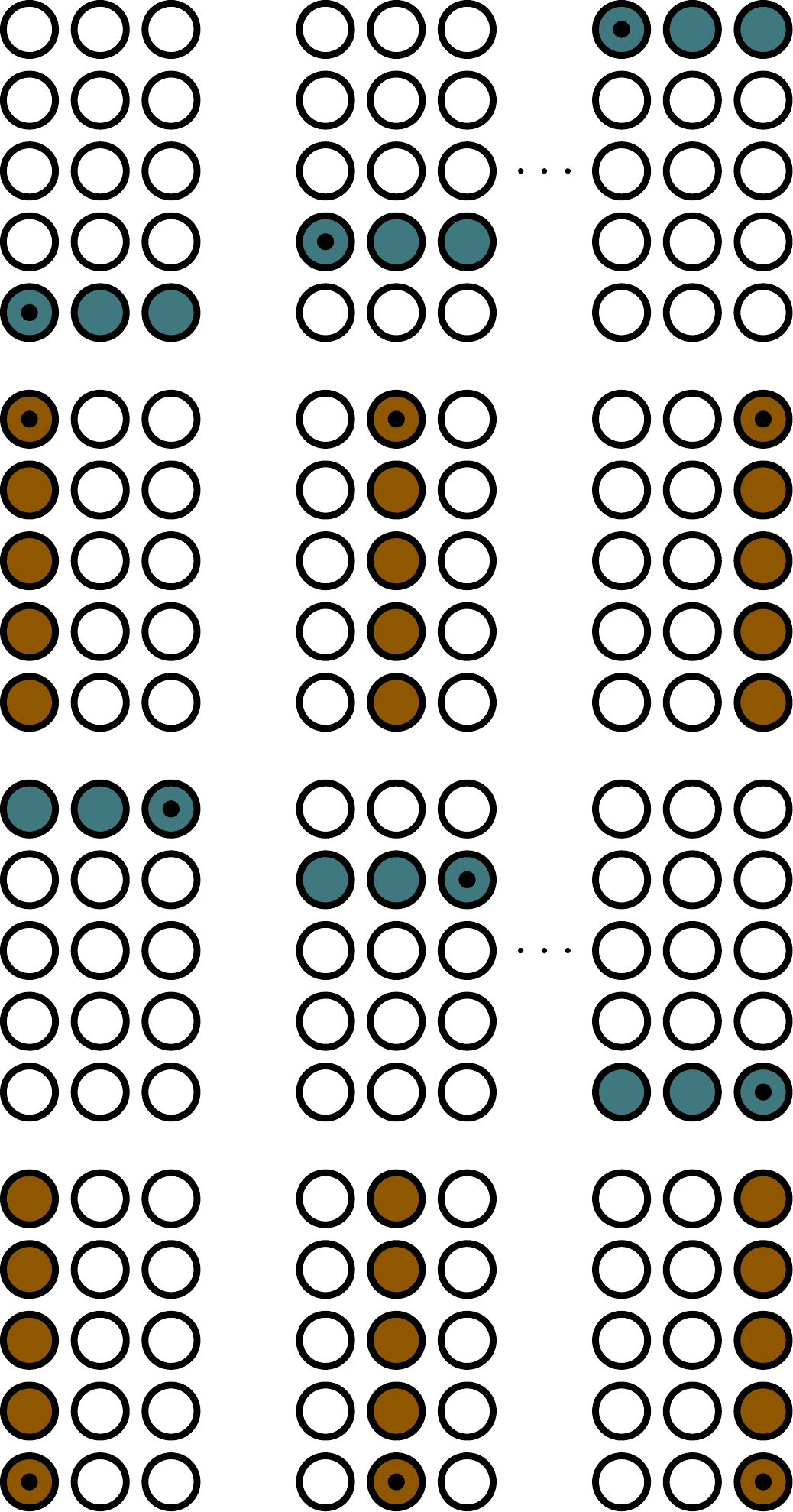}
    \caption{Sweeping scheme of the ALS-based mapping for a PEPS with $D=3$ columns and $n=5$ rows, read row by row from left to right, following~\cite{Scheb2023}. In the horizontal half-sweep (dark blue), the rows are processed one after another, and within the active row the cores are updated from the marked core to the opposite end and back. In the vertical half-sweep (dark orange), the columns are processed in the same way.
    One horizontal and one vertical half-sweep form a full sweep; since the direction is reversed after every full sweep, the figure shows two consecutive full sweeps.
    The control core is omitted for clarity; it forms an additional row and is part of every column.}
    \label{fig:sweeping}
\end{figure}

The local systems~\eqref{eq:als_local_system} are solved core by core in the order illustrated in Fig.~\ref{fig:sweeping}, following the sweeping strategy of Scheb and Noack~\cite{Scheb2023}. A full sweep consists of a horizontal and a vertical half-sweep. During the horizontal half-sweep, the rows of the PEPS are processed successively. Within each active row, the cores are updated sequentially from one end to the other and then back. The vertical half-sweep proceeds analogously, with the columns processed successively and the control core treated as the first element of each column. The traversal direction is reversed after each full sweep.
Unlike the approach of Scheb and Noack~\cite{Scheb2023}, which employs approximate environments with a finite environment dimension and rank-adaptive, two-site bond optimizations, the narrow PEPS considered here permit the use of exact environments.
As discussed in Section~\ref{subsec:peps}, approximate environments do not capture the correlations required here.

Setting up the local system of a core requires the environments of the norm network $\langle y|y\rangle$ and of the
overlap $\langle y|\widehat{B}x\rangle$, i.e.\ both networks with the core removed. Owing to the ladder structure of
the PEPS, with only $D$ columns, these environments can be contracted exactly and assembled from three parts: the
contraction of all rows above the active row $p$ into a single boundary tensor $\mathcal{U}_{p-1}$, the corresponding
contraction of all rows below, $\mathcal{D}_{p+1}$, and the remaining cores of row $p$ itself (cf.\ Fig.~\ref{fig:sweeping}),
\begin{align*}
    \mathcal{N}^{[p,q]} &= \mathcal{U}^{yy}_{p-1}\,\cdot\,\mathrm{row}^{yy}_{p\setminus q}\,\cdot\,\mathcal{D}^{yy}_{p+1},
    \\
    b^{[p,q]} &= \mathcal{U}^{yBx}_{p-1}\,\cdot\,\mathrm{row}^{yBx}_{p\setminus q}\,\cdot\,\mathcal{D}^{yBx}_{p+1}.
\end{align*}
While the cores of row $p$ are updated, the rows above and below do not change, so $\mathcal{U}_{p-1}$ and
$\mathcal{D}_{p+1}$ remain valid and are reused for all cores of the row; only the few cores of row $p$ are contracted
on the fly. These reduced environments are kept for every row, analogous to the left and right interfaces in TT-ALS,
with entire rows taking the role of single cores. When the sweep moves on to the next row, only the boundary that
contains the row just optimized becomes invalid.
It is updated by absorbing this single row, at the cost of one row
contraction instead of a contraction of the whole network. The vertical half-sweep uses the same reduced
environments.
Since the active core then changes its row after every update, the boundary is updated after every
core.
In contrast to approximate schemes such as boundary MPS or belief propagation, no truncation is involved and the
local systems are exact.
The price is the size of the boundary tensors, which grows with the product of the bond
dimensions of $y$, $\widehat{B}$ and $x$ to the power of the number of columns $D$. This restricts the approach to the
narrow PEPS considered here.
Before assembling the local systems, the PEPS is brought into an isometric gauge via QR decompositions along a spanning tree formed by the vertical bonds and the bonds to the control core, analogous to the TT canonical form~\cite{Zaletel2020,Tepaske2021}. The transformation leaves the represented tensor unchanged, but the horizontal bonds, which close the loops of the network, remain ungauged. Consequently, the local norm matrices are not reduced to the identity, although their conditioning is improved.
All results in this work solve the local systems directly by a Cholesky factorization of the explicitly assembled norm matrix $\mathcal{N}^{[p,q]}$. A matrix-free alternative is discussed in Sections~\ref{subsec:opportunities} and~\ref{subsec:limitations}.

\begin{algorithm}[t]
    \SetKwInOut{Input}{Input}
    \Input{Mean strain field $\varepsilon_0 = \mathbf{E}$}
    \While{not converged}{
        $\tau_m = \mathcal{M}_{r_{\mathrm{s}}}\left[\widehat{C}-\widehat{C}_0, \varepsilon_m\right]$\;

        $\hat{\tau}_m = \mathcal{M}_{r_{\mathrm{f}}}\left[\widehat{\mathcal{S}}_D, \tau_m\right]$\;

        $\hat{\varepsilon}_m = \mathcal{M}_{r_{\mathrm{f}}}\left[\widehat{\Gamma}_0, \hat{\tau}_m\right]$\;

        $\varepsilon_{m+1} = \mathbf{E} - \mathcal{M}_{r_{\mathrm{s}}}\left[\widehat{\mathcal{S}}^{-1}_D, \hat{\varepsilon}_m\right]$\;

        \If{$\left\|\frac{\varepsilon_{m+1} - \varepsilon_m}{\mathbf{E}}\right\|_{\mathrm{F}} < \delta_\mathrm{tol}$}{
            break\;
        }

        $m \leftarrow m + 1$\;
    }
    \Return{Local strain field $\varepsilon_{m+1}$}
    \caption{PEPS-based homogenization algorithm.}
    \label{algo:peps}
\end{algorithm}

The ALS-based mapping is used for all steps except the convergence check and the subtraction of the constant mean strain, which can be performed directly as described in Section~\ref{subsec:peps}. Since constant PEPS have a rank-one structure, this subtraction increases the rank of the strain PEPS by at most one. This additional rank is not explicitly accounted for, as the subsequent ALS optimization naturally restores the prescribed rank structure.

In Fourier space, the ALS optimization typically requires slightly higher ranks than those used for the spatial operations. Algorithm~\ref{algo:peps} therefore uses the bond dimension $r_{\mathrm{s}}$ in real space and $r_{\mathrm{f}}$ in Fourier space. Convergence is checked using $\|\varepsilon_{m+1}-\varepsilon_m\|_{\mathrm{F}}$, which would require expensive PEPS contractions. Instead, we obtain this measure as a by-product of the final ALS mapping (inverse SFFT step), using its warm start $y_{m-1}$ and target $\widehat{B}x$. The required inner products are already computed during ALS, avoiding additional contractions.
This leads to the PEPS-based homogenization scheme in Algorithm~\ref{algo:peps}.

\section{Numerical Experiments}
\label{sec:numerics}

\begin{figure*}[pos=t]
    \centering
    \includegraphics[width=\textwidth]{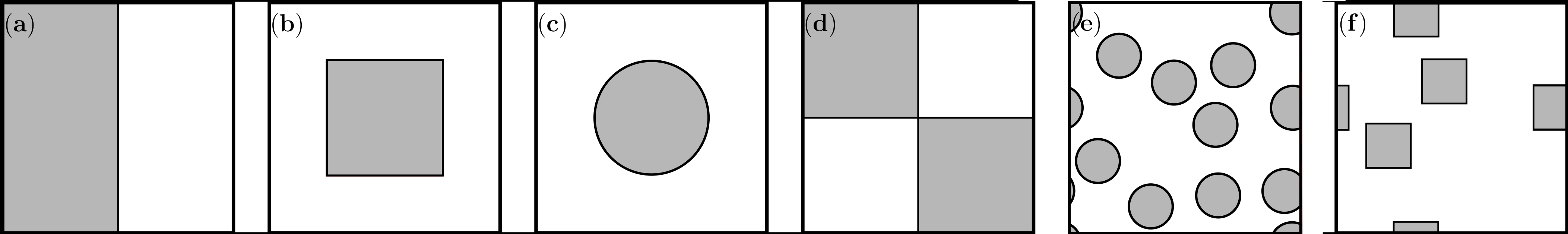}
    \caption{The two-dimensional cross-sections of the six RVE geometries considered in this work: (a) Laminate, (b) Checkerboard, (c) Box, (d) Boxed Fibres,
    (e) Sphere (Circle in two dimensions) and (f) Fibres. The inclusions are shown in gray ($E_1$), while the matrix is shown in white ($E_2$).}
    \label{fig:geometries}
\end{figure*}

All experiments consider two-phase RVEs on the $D$-dimensional unit cell $[0,1]^D$ with periodic boundary conditions. Both phases are
linear elastic and isotropic with Young's moduli $E_1 = 29/3$ and $E_2 = 4/3$, for the inclusions and matrix, respectively, as well as a
common Poisson's ratio $\nu_1=\nu_2 = 1/3$. We consider six geometries of varying complexity, shown in Fig.~\ref{fig:geometries}.
The Laminate, Checkerboard, and Box geometries each contain a single inclusion, with interfaces aligned with the computational grid. The Boxed Fibres geometry contains multiple inclusions, also aligned with the grid. The remaining two geometries feature curved interfaces through a Spherical inclusion, a Circle in two dimensions, and randomly distributed cylindrical Fibres.
Note that the (Boxed-)Fibres geometry is
aligned with the $z$-axis, so the three-dimensional geometry is constant along one direction, whereas the Sphere
is curved in all three directions.
Unless stated otherwise, the fixed-point iteration is stopped at $\delta_{\mathrm{tol}} = 10^{-3}$, and the ALS mappings of the PEPS-based algorithm use the tolerance $\delta_{\mathcal{M}} = 10^{-4}$,
while the stiffness PEPOs are
generated with the tolerance $\delta_{\mathcal{L}}$ given in the respective section. All effective stiffness tensors are
obtained from the three (2D) or six (3D) unit load cases.
The discretization is characterized by the discretization order $n$, corresponding to $N = 2^n$ grid points per dimension and $N^D = 2^{Dn}$ grid points in total.

As references we use the FFT-based homogenization scheme in Algorithm~\ref{algo:fft} and the TT-based scheme in Algorithm~\ref{algo:sfft} with the same discretization and tolerances as described above. The PEPS-based runs are performed on a single
NVIDIA A100 GPU while the TT- and FFT-based algorithms run on a 48-core CPU node.
Further hardware details on the used CPU- and GPU-nodes are provided in Appendix~\ref{app:hardware}.

The experiments proceed from the representation to the solver. Section~\ref{subsec:influenceofpepsarchitectures} selects the PEPS architecture for three dimensions, Sections~\ref{subsec:geometry_vs_tt} and~\ref{subsec:solution_fields} compare the memory of the geometries and of the solution fields with the TT format, Section~\ref{subsec:performance} evaluates the runtime of the PEPS-based scheme, and Section~\ref{subsec:validation} validates it against the FFT-based solver.

\subsection{Influence of the Architecture}
\label{subsec:influenceofpepsarchitectures}

\begin{figure*}[pos=hb]
    \centering
    \includegraphics[width=\textwidth]{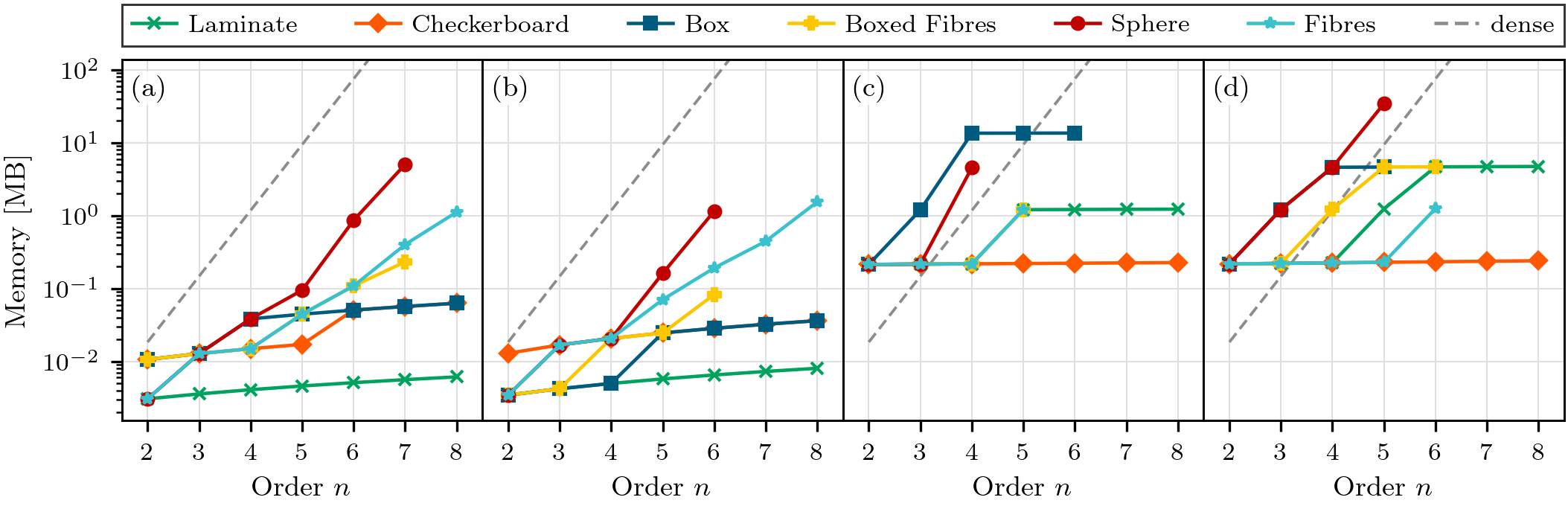}
    \caption{Memory of the three-dimensional stiffness PEPO over the discretization order $n$ for the (a) flat,
    (b) tower, (c) cylinder and (d) ring architectures of Fig.~\ref{fig:peps_architectures}(b).
    The fit tolerance was set to $\delta_{\mathcal{L}} = 10^{-6}$, while the dashed gray line denotes the dense stiffness tensor.}
    \label{fig:architectures}
\end{figure*}

We first identify suitable PEPS architectures for the three-dimensional setting from the four candidates shown in Fig.~\ref{fig:peps_architectures}(b): flat, tower, cylinder, and ring. For each geometry and discretization order $n$, we generate the stiffness PEPO using Algorithm~\ref{alg:peps_generation} with a tolerance of $\delta_{\mathcal{L}} = 10^{-6}$. Starting from the smallest bond dimension at $r=2$, we progressively increase $r$ until the target accuracy is reached. Figure~\ref{fig:architectures} compares the resulting memory requirements of the four architectures as a function of the discretization order $n$, using the dense stiffness tensor as a reference.

The flat and tower architectures exhibit considerably better memory scaling than the dense tensor for all considered geometries. For the Laminate, Checkerboard, and Box geometries, the memory requirements remain almost constant over the considered range of discretization orders. This is explained by the saturation of the required bond dimension at $r = 2$--$4$, as shown in Appendix~\ref{app:ranks}. For the Boxed Fibres, Sphere and Fibres geometries, however, the memory requirements continue to grow exponentially beyond $n = 4$, following a trend similar to that of the dense reference, albeit at a lower rate.

The cylinder and ring architectures exhibit similar saturation behavior for the Laminate and Checkerboard geometries, but require between about four times (Checkerboard) and almost three orders of magnitude (Laminate) more memory than the flat and tower architectures. This can be attributed to their higher connectivity, which naturally leads to increased memory requirements for a fixed bond dimension. For the Box and the Sphere, their memory requirements exceed those of the dense tensor even at $n = 4$--$5$. Furthermore, except for the Laminate and the Checkerboard, their construction is limited to $n = 4$--$6$ due to runtime constraints.

Interestingly, the memory requirements for the Laminate geometry exhibit distinct jumps for the cylinder and ring architectures, which do not occur for the flat and tower architectures. These jumps coincide with increases in the bond dimension required to represent the stiffness tensor. However, since the flat and tower architectures are contained within the cylinder and ring architectures, these increases do not reflect a limitation of the underlying representation. Rather, they indicate that the optimization procedure fails to identify the more efficient representations within the enlarged search space.
The flat architecture requires the same bond dimension as the tower, except for the Box at $n = 4$, and from $n = 4$ on needs between $0.6$ and $1.9$ times the memory of the tower, see Fig.~\ref{fig:app_flat_tower} in Appendix~\ref{app:ranks}.
Based on these observations, all subsequent experiments are restricted to the flat and tower architectures.

\begin{figure*}[pos=t]
    \centering
    \includegraphics[width=\textwidth]{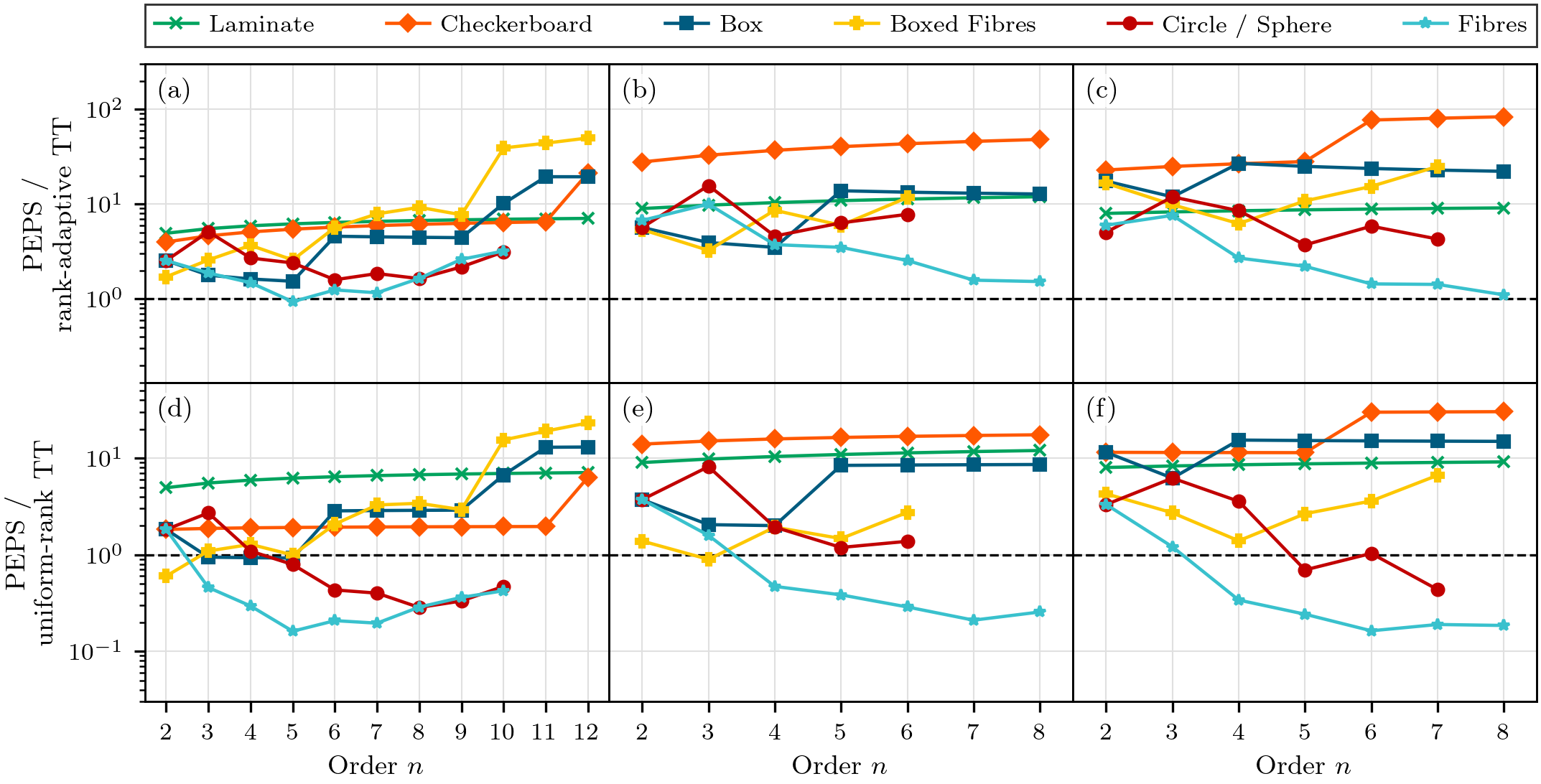}
    \caption{Memory of the stiffness PEPO relative to the TT of the same field over the discretization order $n$, for (a,d) 2D, (b,e) 3D with tower and (c,f) 3D with flat architecture. Top row: relative to the rank-adaptive TT; bottom row: relative to the uniform-rank TT. Values below one (dashed black line) mean that the PEPO needs less memory. Fit tolerance $10^{-6}$.}
    \label{fig:architectures_main}
\end{figure*}

\subsection{Representation of the Geometry}
\label{subsec:geometry_vs_tt}

Before applying the PEPS-based algorithm, we first generate the two- and three-dimensional stiffness PEPO of the RVEs and compare its memory requirements with those of a TT representation of the same geometry. This comparison addresses the central question of this work, whether the PEPS connectivity represents curved interfaces more compactly.
For the TT-based reference we report two variants:
(i) the rank-adaptive TT obtained by TT-SVD and (ii) a TT with the same maximal rank on all bonds.
The latter corresponds to the uniform bond dimension used in the PEPO format and therefore represents its natural TT counterpart. Both representations are obtained at the same accuracy as the PEPO. Figure~\ref{fig:architectures_main} summarizes the results in terms of memory ratios. The absolute memory requirements for all six geometries are provided in Figs.~\ref{fig:geometry_expressivity} and~\ref{fig:geometry_2D} in Appendix~\ref{app:geometry_abs}.

Compared with the rank-adaptive TT, shown in Fig.~\ref{fig:architectures_main}(a)--(c), the axis-aligned geometries show lower memory consumption than both PEPS architectures.
In the two-dimensional case, the ratios lie between $1$ and $10$ up to $n = 9$ and rise to up to $50$ for the Box, the Boxed Fibres and the Checkerboard at the highest orders, while
in the three-dimensional setting they vary by a factor of about $9$
for the Laminate to $50$ for the Checkerboard with the tower and up to $84$ with the flat architecture. These axis-aligned fields have an exact low-rank TT structure, which the PEPS cannot improve on but
pays for with its higher connectivity.
For the cases that are naturally challenging for the TT format, i.e. for curved geometries, this picture changes. For the Fibres, the ratio between
PEPS and rank-adaptive TT decreases from $6$--$10$ at $n = 2$--$3$ to $1.1$--$1.5$ at $n = 8$ in the three-dimensional setting.
The Sphere, whose interface is curved in all three directions, shows no such decrease beyond $n = 4$ and remains about four to eight times larger than the rank-adaptive TT. In two dimensions, the Fibres reach parity with the rank-adaptive TT at $n = 5$ with a ratio of $0.94$ and stay below $1.3$ up to $n = 7$.

Against the uniform-rank TT, shown in Fig.~\ref{fig:architectures_main}(d)--(f), the PEPO exhibits the same overall trend for the axis-aligned geometries.
However, for the Fibres the PEPO is up to $6$ times smaller from $n = 4$.
In the two-dimensional case, this benefit deteriorates above $n=7$, which could indicate that the optimizer cannot find the optimal solution any more.
For the Sphere in three dimensions, only the flat architecture beats the uniform-rank TT, at $n = 5$ and $n = 7$, while the tower stays above it. For the Circle in two dimensions, the PEPO is smaller from $n = 5$ on.

These results indicate that PEPOs can offer memory advantages over uniform-rank TTs for curved geometries. For the Fibres in three dimensions, the ratio to the rank-adaptive TT also decreases with the order, but a crossover lies beyond the orders reachable by the fits.

\begin{figure*}[pos=t]
    \centering
    \includegraphics[width=\textwidth]{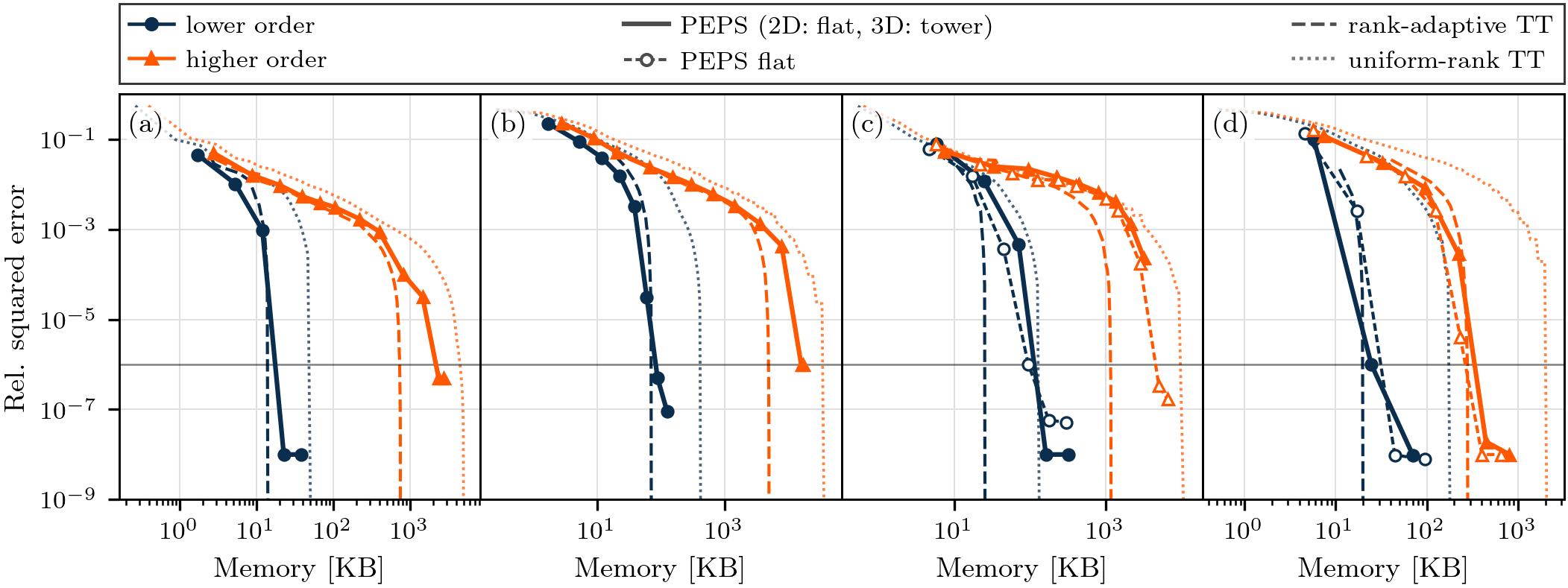}
    \caption{Accuracy--memory trade-off of the stiffness field for (a) Circle and (b) Fibres in 2D and (c) Sphere and (d) Fibres in 3D. Each panel shows a lower and a higher order $n$, namely $n = 6$ (dark blue, circles) and $n = 10$ (orange, triangles) in 2D and $n = 5$ and $n = 7$ in 3D. The line style distinguishes the methods, the PEPO at fixed bond dimension with the flat architecture in 2D and the tower architecture in 3D (solid, filled markers) and in 3D additionally with the flat architecture (dashed, open markers), the rank-adaptive TT (dashed) and the TT with uniform rank (dotted). The horizontal line marks the fit tolerance $10^{-6}$.}
    \label{fig:geometry_error_memory}
\end{figure*}

So far, the comparison has focused on the memory requirements of the different formats at a single fixed approximation tolerance. This, however, provides only a partial picture, as it does not capture how the memory requirements evolve with increasing accuracy.
We therefore trace the
full accuracy--memory curve for the three formats. Since we are mostly interested in scenarios where TT becomes impractical, we focus on the two relevant hard cases. Figure~\ref{fig:geometry_error_memory} shows the result for the Circle and the Fibres in two and the Sphere and the Fibres in three dimensions.
Both TT curves are characterized by a sharp drop.
Below a certain memory, the error decreases only slowly to about $10^{-3}$--$10^{-2}$. Once the rank reaches the exact rank of the field the error falls to machine precision.
This is expected for a format like TT with explicit construction guarantees.
The PEPO
curves lie mostly between the adaptive and the uniform-rank TT. In the three-dimensional setting, the PEPO reaches the tolerance of $10^{-6}$
with less memory than the uniform-rank TT, by a factor of about five to eight for the Fibres, but still needs $1.2$ to $1.6$ times the memory of the
rank-adaptive TT, whose drop occurs earlier. For the Sphere at $n = 7$, only the flat architecture reaches the tolerance, with less than half the memory of the uniform-rank TT but four times that of the rank-adaptive TT.
In two dimensions, the PEPO matches the rank-adaptive TT at moderate accuracies of $10^{-2}$--$10^{-3}$ in some cases, but falls behind towards the fit tolerance. For the Fibres at $n=10$, this gap is already a factor of $2.5$ at moderate accuracies, consistent with the solution fields in Section~\ref{subsec:solution_fields}. At the fit tolerance, the gap grows with the order, from $1.6$ to $3.2$ for the Circle and from $1.25$ to $3.3$ for the Fibres between $n=6$ and $n=10$.

In Fig.~\ref{fig:geometry_error_memory}, each PEPO marker is the best loss reached over five random initializations at that bond dimension within the time budget. The curves show the lower envelope over $r$, since a PEPO of bond dimension $r+1$ contains every PEPO of bond dimension $r$.
Both TT curves show the better of the standard and the Z-ordering.

Compared with a TT of the same uniform rank, the PEPS requires less memory by distributing correlations across two directions. Against the rank-adaptive TT, this advantage is lost to the higher connectivity and the uniform bond dimension of the PEPS, whereas the rank-adaptive TT concentrates large ranks on the few cuts between coarse and fine scales.
Since the fits provide only upper bounds on memory, the observed gap reflects both representation and optimization. A rank-adaptive PEPS is currently impractical, as it would require searching over all bond-dimension combinations without explicit construction guarantees, see Section~\ref{sec:peps_homogenization}. Truncating individual bonds of a converged uniform solution followed by re-optimization also failed to recover comparable accuracy.

\subsection{Representation of the Solution Fields}
\label{subsec:solution_fields}

\begin{figure*}[pos=t]
    \centering
    \includegraphics[width=\textwidth]{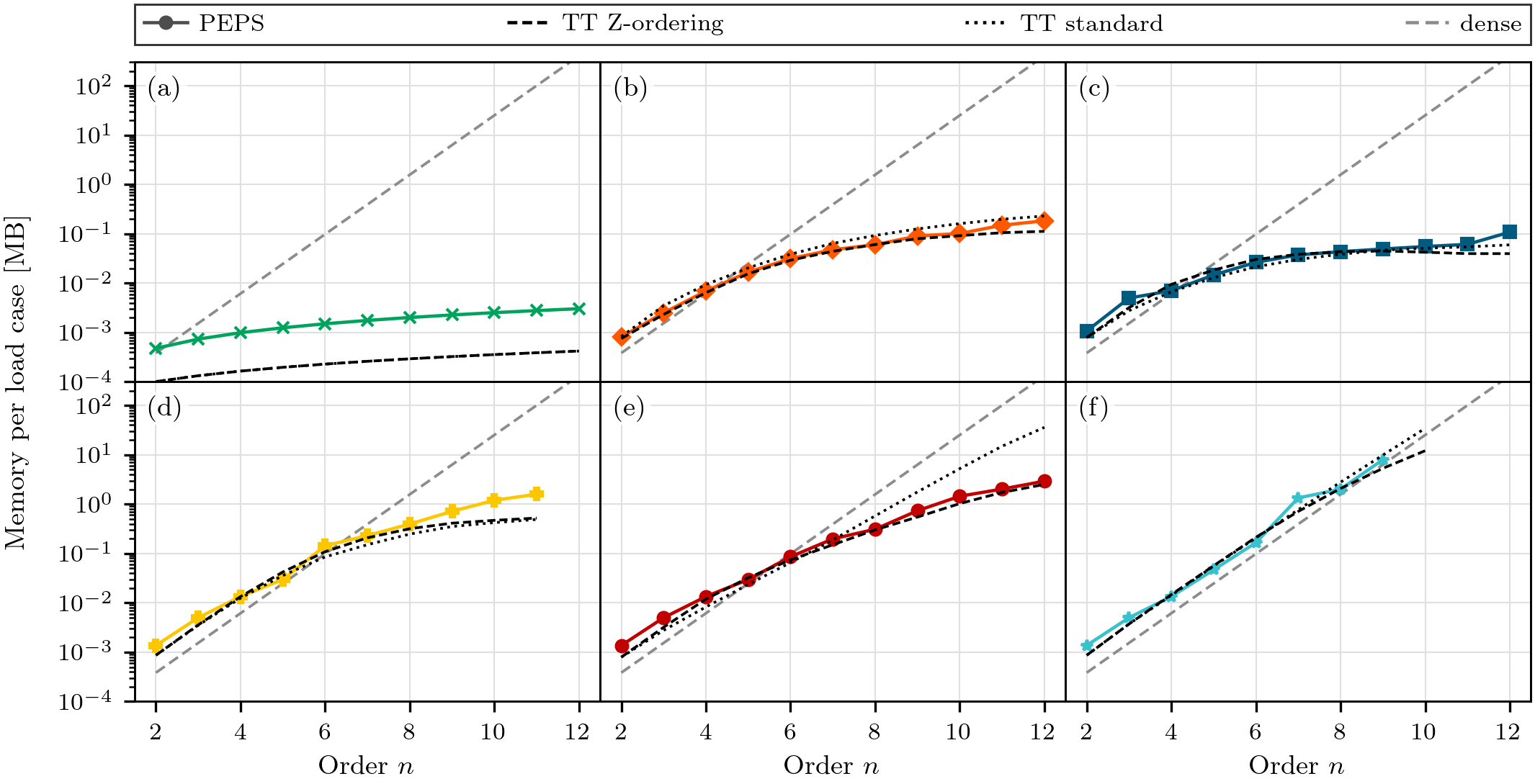}
    \caption{Memory of the two-dimensional strain field at $10^{-4}$, averaged over the three load cases, for (a) Laminate, (b) Checkerboard, (c) Box, (d) Boxed Fibres, (e) Circle and (f) Fibres: PEPS (colored), TT in standard (black dotted) and Z-ordering (black dashed), and the dense field (gray).}
    \label{fig:solution_fields}
\end{figure*}

Beyond the geometry representation, the solution fields provide a direct measure of the potential memory savings achievable with PEPS. We therefore first assess how efficiently converged strain fields can be represented in PEPS before considering the PEPS-based solver itself. For each load case, the converged fields obtained from the FFT-based solver are independently fitted with a PEPS to a prescribed accuracy of $10^{-4}$. The resulting memory requirements are compared with those of TT representations of the same fields, which closely match those obtained directly from the TT solver, as shown in Fig.~\ref{fig:solution_fields}.

For the Box and Checkerboard, PEPS and TT require comparable memory up to $n=11$. For the Circle, PEPS closely matches the TT with Z-ordering across the entire range, requiring $2.9$\,MB compared to $2.5$\,MB at $n=12$, with both growing by a factor of approximately $1.7$ per order. In contrast, the standard TT ordering requires up to $14$ times more memory, reaching $36$\,MB at $n=12$ and growing by a factor of approximately $2.8$ per order. For the Fibres, PEPS already requires more memory than TT at $n=9$, with $8.0$\,MB compared to $5.3$\,MB. For the Laminate, PEPS needs about five to seven times more memory than TT over the entire range, and for the Boxed Fibres up to three times more from $n = 9$ on.

\begin{figure*}[pos=t]
    \centering
    \includegraphics[width=\textwidth]{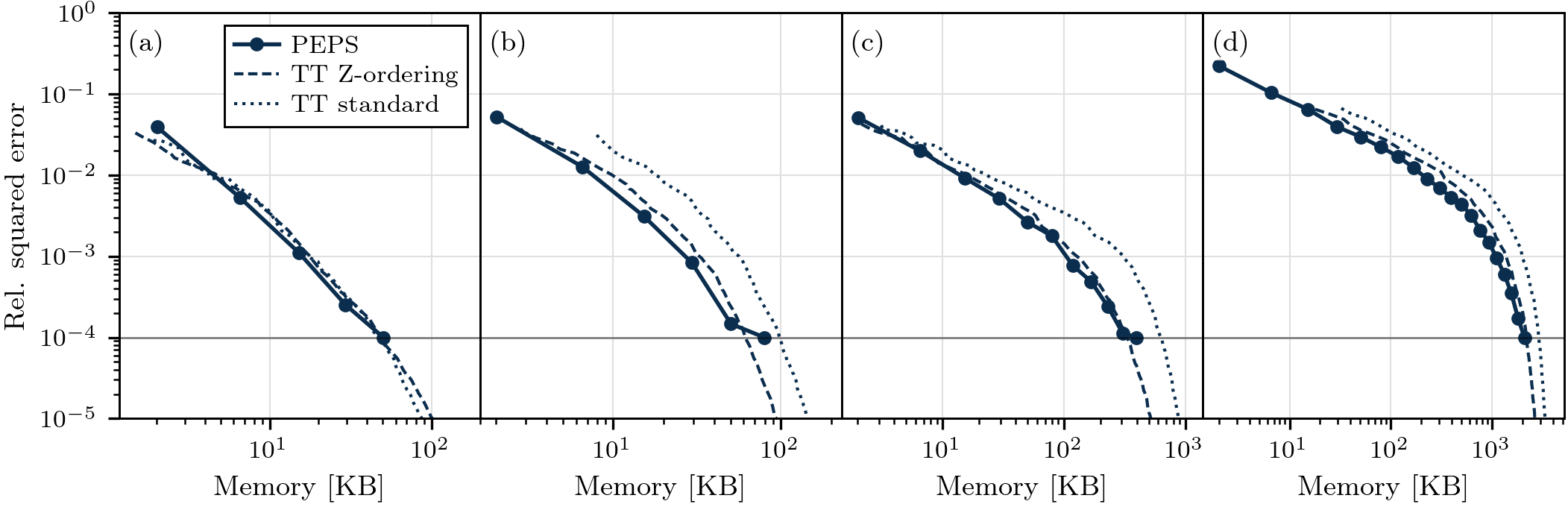}
    \caption{Accuracy--memory trade-off of the two-dimensional strain field at $n = 8$ (load case 0) for (a) Box, (b) Checkerboard, (c) Circle and (d) Fibres: relative squared error over memory for the PEPS (solid, one marker per bond dimension of the fit) and the rank-adaptive TT in Z-ordering (dashed) and standard ordering (dotted). The horizontal line marks the fit tolerance $10^{-4}$.}
    \label{fig:solution_error_memory}
\end{figure*}

As for the geometry, a single tolerance does not reveal how memory requirements depend on the desired accuracy. Figure~\ref{fig:solution_error_memory} therefore compares the accuracy--memory curves of the strain fields at $n=8$. For PEPS, these are obtained from successive bond dimensions, while the TT curves include all truncations of the TT-SVD with both standard and Z-ordering. At the fit tolerance of $10^{-4}$, PEPS approaches the rank-adaptive TT with Z-ordering.  At lower accuracies of $10^{-2}$--$10^{-3}$, PEPS becomes more memory-efficient, requiring up to $37\,\%$ less memory than the Z-ordered TT at $n=8$, with a typical reduction of about $20\,\%$ across all four geometries. Higher orders are omitted because, for $n\geq9$, the fits were initialized at the bond dimension of the preceding order and therefore do not cover this accuracy regime. Overall, PEPS comes closer to the best TT representation for solution fields than for geometry representation, but does not surpass it at the fit tolerance, which may partly be due to the non-optimal ALS fit compared with the quasi-optimal TT-SVD truncation.

\subsection{Computational Performance}
\label{subsec:performance}

The previous sections examined how efficiently the PEPS represents the geometry and the solution
fields when they are fitted to given data. We now turn to the PEPS-based solver itself, in which every step of the
fixed-point iteration is carried out as an ALS mapping in the PEPS format according to Algorithm~\ref{algo:peps}, so that the costs and the errors of the
individual mappings accumulate over the iterations.

\begin{figure*}[pos=t]
    \centering
    \includegraphics[width=\textwidth]{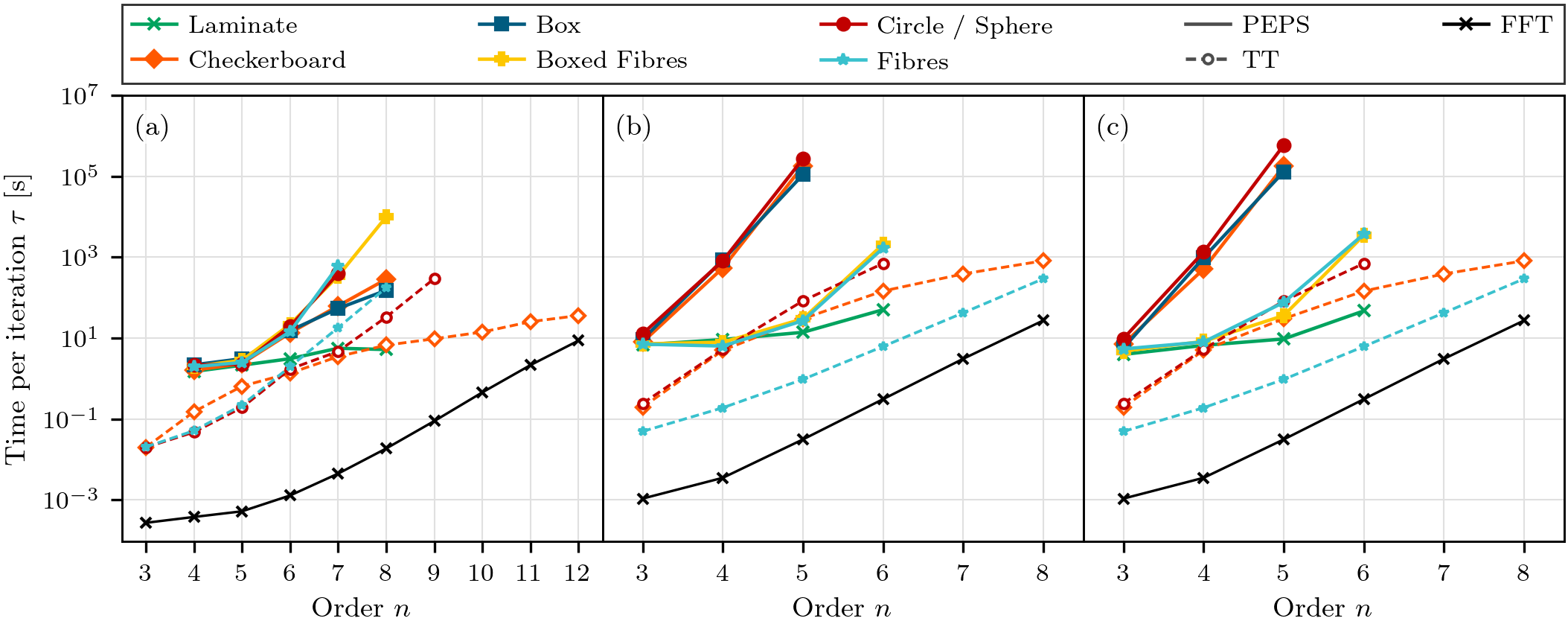}
    \caption{Median time per iteration $\tau$ over the discretization order $n$ for (a) two-dimensional RVEs and three-dimensional RVEs with the (b) flat and (c) tower architecture: PEPS on the A100 GPU (solid, filled markers; at most eight iterations per load case), rank-adaptive TT on the CPU (dashed, open markers; available for Checkerboard, Circle and Fibres) and FFT on the CPU (black), which does not depend on the geometry.}\label{fig:performance}
\end{figure*}

Figure~\ref{fig:performance} compares the median time per iteration $\tau$ of the PEPS- and the TT-based solver.
In two dimensions, PEPS is $4$ to $45$ times slower than TT at $n=4$ and $5$. Beyond $n=5$, the cost becomes strongly geometry-dependent. For the Box, the iteration time reaches $152$\,s at $n=8$, even though the strain bond dimension has already saturated at $r=19$--$20$. This increase is therefore primarily driven by the growing number of cores and the resulting increase in the complexity of the ALS optimization. For curved geometries, the bond dimension continues to grow to about $r = 30$ at $n = 7$, and one iteration takes several minutes, one to two orders of magnitude longer than for the TT.
The representations inside the solver are not compact either. The strain field of the Box at $n=8$ requires $2.95$\,MB and thus more than the full field with $1.6$\,MB, and about $70$ times more than the PEPS fitted to the converged field at $10^{-4}$ in the previous section. For the Circle at $n = 7$, the strain field reaches $11.2$\,MB at $r = 31$, about $28$ times the full field and more than $50$ times the PEPS fitted at $10^{-4}$.

In three dimensions, one PEPS iteration takes $4$--$13$\,s at $n = 3$ against $0.05$--$0.24$\,s for the TT, and the runs
at $n = 4$ show where the method breaks down.
Box, Checkerboard and Sphere need $r = 10$--$12$, $500$--$1350$\,s per
iteration and up to $40$\,GB of host and GPU memory, since the local systems of the ALS sweeps grow as $r^{8}$. At $n = 5$, one iteration takes more than a day for the Box, Checkerboard and Sphere, whereas the Laminate, Fibres and Boxed Fibres stay below two minutes and reach $n = 6$ with at most about one hour per iteration. For the Checkerboard and the Sphere at $n = 5$, this is three and a half to almost four orders of magnitude slower than the TT.
At large $r$, the flat architecture is faster than the tower for most geometries.

Against the FFT, the gap is two to seven orders of magnitude, depending on the geometry and the order. One FFT iteration on the CPU takes $0.3$\,ms to $8.7$\,s in
two dimensions and $1$\,ms to $27$\,s in three dimensions, independently of the geometry. A benefit of the PEPS can therefore only be expected where the full grid no longer fits into memory,
which lies beyond the orders reachable with the current implementation. For the TT format, such a crossover with the FFT has been observed for axis-aligned geometries, at $n = 11$ for the two-dimensional and at $n = 7$ for the three-dimensional Laminate~\cite{Hauck2025}, whereas no crossover is expected for curved interfaces. These are precisely the geometries for which the PEPS format promises an advantage, but the orders required to reach a crossover lie beyond the current PEPS-based solver. Assessing it requires progress on the limitations discussed in Section~\ref{subsec:limitations}.

\subsection{Validation}
\label{subsec:validation}

Having assessed its cost, we verify that the PEPS-based solver reproduces the FFT-based solution on the same discretization.
As a measure, we
use the relative deviation of the effective macroscopic stiffness tensor,
\begin{align}
    \Delta_{\mathrm{rel}} = \frac{\|\mathbf{C}^{\mathrm{eff}} - \mathbf{C}^{\mathrm{eff}}_{\mathrm{FFT}}\|_{\mathrm{F}}}
                            {\|\mathbf{C}^{\mathrm{eff}}_{\mathrm{FFT}}\|_{\mathrm{F}}},
    \label{eq:validation_error}
\end{align}
where $\mathbf{C}^{\mathrm{eff}}_{\mathrm{FFT}}$ is computed with Algorithm~\ref{algo:fft} using the same
setup.

\begin{figure*}[pos=t]
    \centering
    \includegraphics[width=\textwidth]{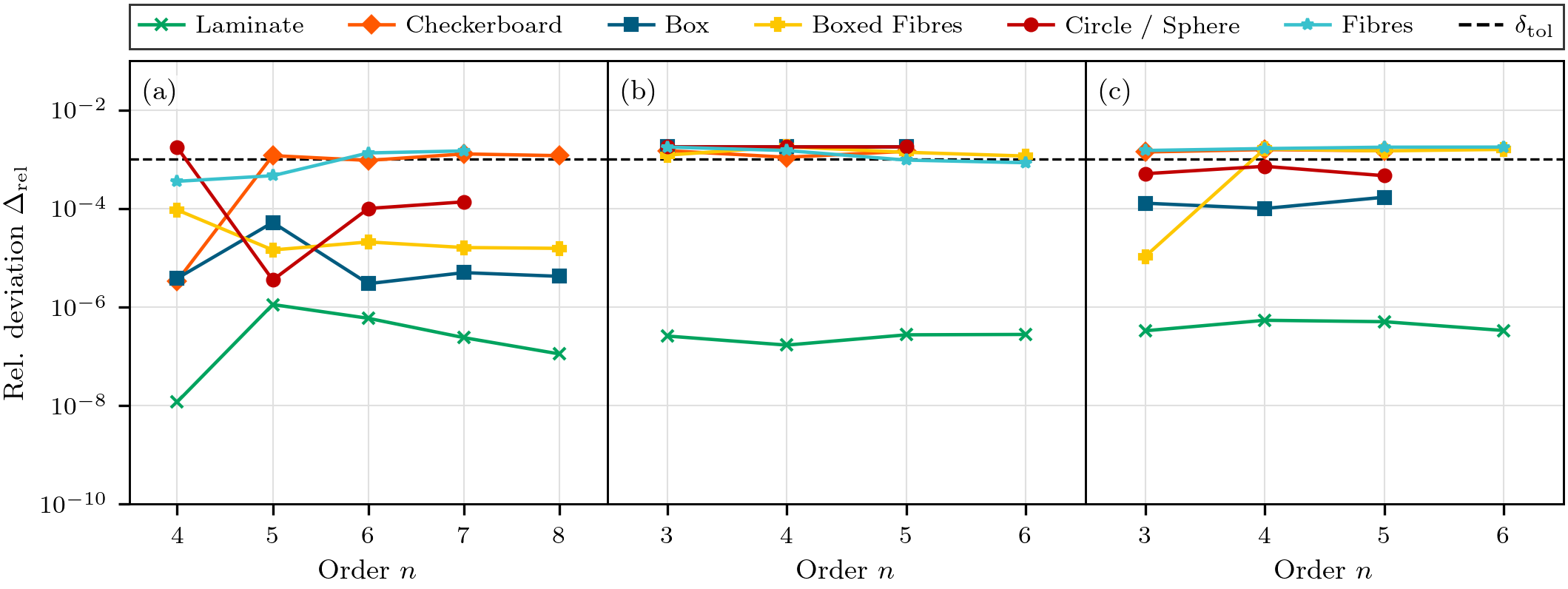}
    \caption{Relative deviation $\Delta_{\mathrm{rel}}$ of the effective stiffness from the FFT reference over the discretization order $n$ for (a) two-dimensional RVEs and three-dimensional RVEs with the (b) flat and (c) tower architecture. The black dashed line marks the convergence threshold $\delta_{\mathrm{tol}} = 10^{-3}$.}
    \label{fig:validation}
\end{figure*}

Figure~\ref{fig:validation} shows $\Delta_{\mathrm{rel}}$ over the discretization order. For all geometries and orders and for both architectures, the PEPS-based solver reproduces the FFT reference at the level of the convergence threshold $\delta_{\mathrm{tol}} = 10^{-3}$. The Laminate reaches $10^{-8}$--$10^{-6}$, and the Box and the Boxed Fibres in 2D stay below $10^{-4}$. The deviation exceeds the threshold by at most a factor of $1.8$, for the Checkerboard, the Fibres and the Circle at $n = 4$ in two dimensions and for most three-dimensional runs.

\begin{figure*}[pos=t]
    \centering
    \includegraphics[width=\textwidth]{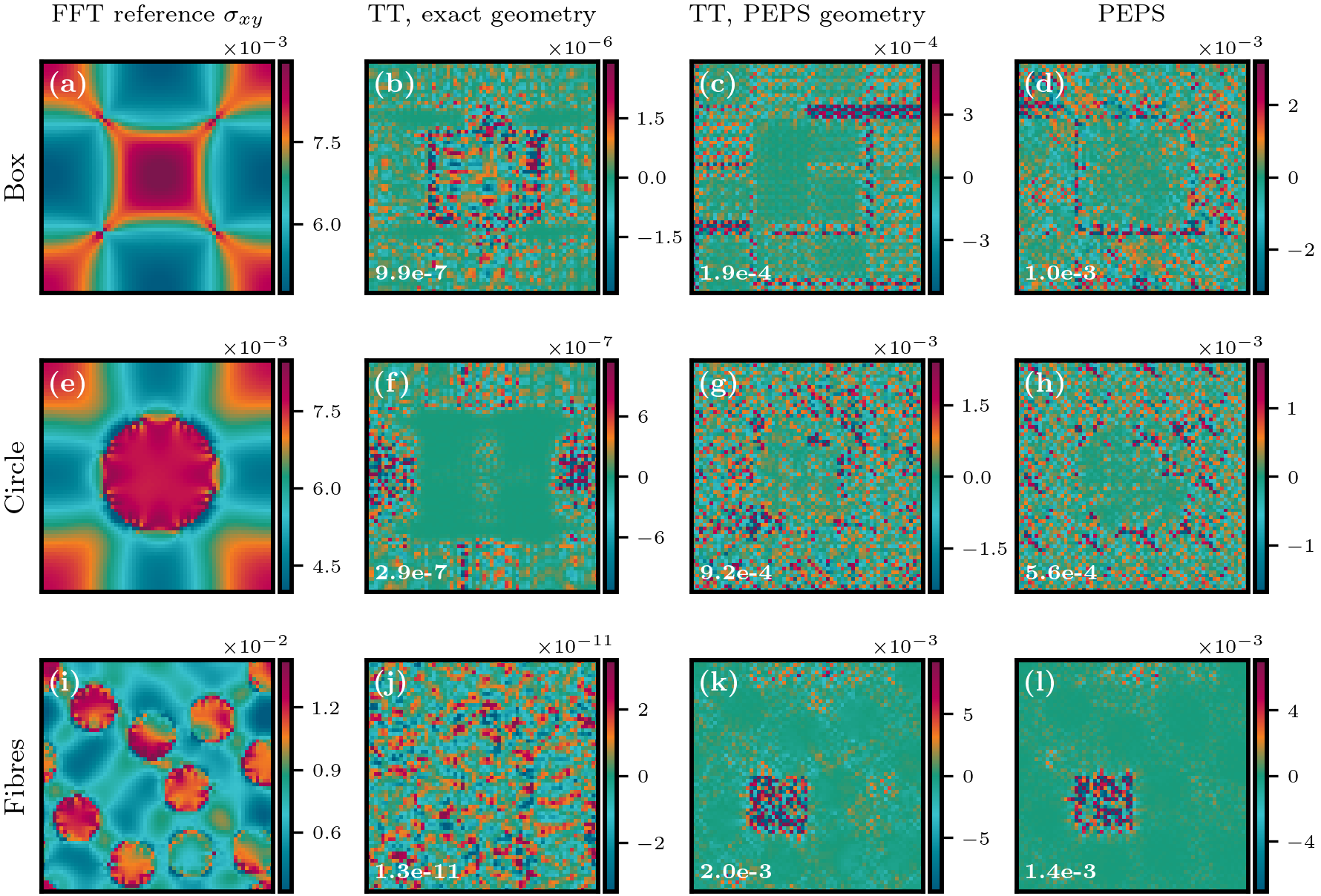}
    \caption{Local stress $\sigma_{xy}$ of the FFT solution (first column) and pointwise signed relative error $\delta_{\boldsymbol{\sigma},xy}(\mathbf{x})$ for the Box (top), Circle (middle) and Fibres (bottom), two-dimensional, $n = 6$, shear load case: TT with the exact stiffness TT (second column), TT with the fitted stiffness PEPO (third column) and the PEPS-based solver (fourth column). The number in each error panel is the relative $L_2$ error of the field.}
    \label{fig:error_maps}
\end{figure*}

Figure~\ref{fig:error_maps} resolves the deviation locally for a two-dimensional shear load case at $n = 6$, computed with $\delta_{\mathrm{tol}} = 10^{-4}$ and $\delta_{\mathcal{M}} = 10^{-6}$.
With the exact stiffness TT, the TT-based solver reproduces the FFT stress field to $10^{-6}$ or below. With the fitted
stiffness PEPO converted exactly to a TT, the error of the same solver rises by several orders of magnitude to within a factor of five of the PEPS solution, and both share their spatial pattern, along the interface for the Box and in a localized region for the Fibres. The remaining deviation therefore stems predominantly from the fitted geometry and not from the ALS mappings within the iteration.

The experiments thus separate expressivity from efficiency. The PEPS represents the curved geometries more compactly than a TT with uniform rank, but undercuts the rank-adaptive TT only at moderate accuracies, while each iteration of the PEPS-based solver is slower than those of both reference schemes and the memory of the local ALS problems limits the bond dimension to about $30$ in two and $12$ in three dimensions.
Section~\ref{sec:opportunities_limitations} discusses the causes of this gap.

\section{Opportunities and Limitations}
\label{sec:opportunities_limitations}

The results raise the question whether the gap to the TT format is inherent to PEPS or a consequence of the current algorithms. Section~\ref{subsec:opportunities} identifies the structural properties that favor PEPS for quantics representations, and Section~\ref{subsec:limitations} the algorithmic limitations that currently prevent these properties from translating into faster solvers.

\subsection{Opportunities}
\label{subsec:opportunities}

Although TT is often more efficient, its one-dimensional structure limits its ability to capture multidimensional correlations, particularly in piecewise constant functions such as the geometries considered here. Alternative orderings, such as Z-ordering, mitigate this issue by grouping similar scales~\cite{Gourianov2022}, but cannot eliminate it.

PEPS, in contrast, represent multidimensional correlations
directly through their network connectivity, without requiring a mapping onto a one-dimensional chain. Our results show
that this pays off against a chain with the same uniform rank.  The rank-adaptive TT, however, recovers
this gain (Section~\ref{subsec:geometry_vs_tt}), so that an advantage over
the best TT remains only at moderate accuracies, where the PEPS needs up to $37\,\%$ less memory for the solution
fields, see Fig.~\ref{fig:solution_error_memory}. Applications that require only such accuracies, e.g.\ preconditioners,
initial guesses or coarse estimates of the effective properties, are therefore the most promising use of the format.

Notably, these results were obtained using PEPS architectures
without any construction guarantees, with the tensors determined
entirely through optimization. A construction algorithm that
directly generates a PEPS from a given high-order tensor, analogous
to the TT-SVD algorithm \cite{Oseledets2011}, could therefore
eliminate the fitting cost and help determine how much of the
observed gap to the rank-adaptive TT is attributable to the optimization
rather than the representation itself.

Beyond these results, the study points to three opportunities. First, for curved geometries the memory of the PEPS
grows more slowly with the discretization order than that of the TT. For the Fibres in three dimensions, the PEPO
starts at six to ten times the memory of the rank-adaptive TT and reaches roughly the same memory at $n = 8$. For the
strain field of the Circle, the memory of the PEPS, like that of the TT with Z-ordering, on average less than doubles per order,
whereas the TT in standard ordering grows almost threefold. However, a crossover with the best TT lies beyond the currently accessible
orders. Second, the algorithmic setting is more favorable
than in many-body physics. The quantics
lattices are only two or three sites wide independently of the resolution, so that exact contraction remains feasible
and any acceleration of the PEPO application carries over directly to the total runtime.
Third, the local systems of
the ALS sweeps can be solved matrix-free. This removes the memory peaks of the explicit systems and makes larger bond
dimensions accessible. Their poor conditioning currently requires many iterations of the conjugate gradient method, but
with a suitable preconditioner the matrix-free solve could outperform the direct solve in both memory and runtime.

\subsection{Limitations}
\label{subsec:limitations}

Despite this potential, the computational cost of PEPO applications remains the main obstacle. While TT ranks of several hundreds or
thousands are routinely tractable, the bond dimensions reached here stay at about $r = 30$.
A PEPS core with four
virtual bonds stores $\mathcal{O}(dr^4)$ instead of the $\mathcal{O}(dr^2)$ entries of a TT core~\cite{Verstraete2004}, and the
contraction of the norm network scales with an even higher power of $r$~\cite{Orus2014,Lubasch2014}. For the tower
architecture, the largest intermediate tensor already requires about $24\,\mathrm{GB}$ at $r = 10$, and applying a PEPO
multiplies the bond dimensions further.
The same bottleneck limits full-update iPEPS calculations, which reached bond dimensions beyond six only recently by slicing the contractions and distributing them over up to $64$ GPUs~\cite{Arora2026}.
The matrix-free solution of the local systems avoids their memory peaks, but none of the remedies we tested reduced
the number of matrix--vector products enough to make it competitive in runtime. These were preconditioners built from
Kronecker products of per-bond factors~\cite{VanLoan1993,Langville2004}, an isometric gauge centered on the active
core~\cite{Zaletel2020,Tepaske2021}, motivated by the observation that a suitable gauge improves the conditioning of the
norm matrix~\cite{Lubasch2014,Phien2015}, and the block variant of the conjugate gradient method~\cite{OLeary1980}.

Many of these difficulties trace back to the lack of a canonical form. In a TT, every bond separates the network, so
that successive QR decompositions yield a canonical form in which local SVD truncation errors translate directly into the
global error. PEPS bonds do not separate the network, and the theory behind canonical forms is known only for special
classes such as (block-)injective PEPS~\cite{Cirac2021}, far from the narrow quantics lattices with physical dimension
two considered here.
In general, central questions such as the stabilization of numerical methods by canonical forms are
even undecidable~\cite{Scarpa2020}.

Existing remedies either impose a canonical form only approximately, as isometric tensor networks~\cite{Zaletel2020,Tepaske2021} or the conversion of a general PEPS into a canonical form~\cite{Haghshenas2019}, or fix the gauge of a bond before its truncation, which requires either the environment of that bond, i.e.\ the expensive contraction of the full norm network~\cite{Evenbly2018}, or a tree-like network, as for belief-propagation gauges~\cite{Tindall2023,Alkabetz2021}.

In the architectures considered here, the vertical bonds and the bonds to the control core form a spanning tree, and the horizontal bonds close the loops. The isometric gauge along this tree improves the conditioning of the ALS problems (Section~\ref{subsec:peps_algorithm}), but it leaves the horizontal bonds ungauged and is not a canonical form of the full network.

Without a canonical form, every operation that increases the bond dimension, in particular the application of an
operator, requires a compression whose global error is hard to control. Local SVD truncations are cheap but unreliable,
since a locally small singular value may still matter globally, and gauges can only mitigate this
problem~\cite{Evenbly2018,Tindall2023}. Optimization-based compression, such as the full update~\cite{Lubasch2014,Phien2015}
or the ALS mapping used here, controls the error directly but requires repeated contractions of norm networks that easily
reach tens of gigabytes, and combining both still requires the untruncated network to fit into memory. A method that
establishes a canonical form at fixed rank would address all of these issues and could also provide the construction
guarantees currently missing for PEPS.

\section{Conclusions}
\label{sec:conclusions}

In this work, we used FFT-based computational homogenization as a test case to examine how far PEPS can be taken for a
classical problem in which the TT format struggles, namely materials with curved interfaces, and whether their
multidimensional connectivity overcomes the rank growth of the TT format. To this end, we developed a PEPS counterpart of the SFFT-based scheme, which assembles the SFFT-PEPO from SFFT-TTOs, fits the stiffness PEPO by optimization and replaces every operator application of the fixed-point iteration by an ALS mapping. Among the
three-dimensional architectures that could be used for finite PEPS, the flat and the tower architecture are the practical choice to close the PEPS boundary conditions. More involved architectures contain them, but the
optimization does not find their efficient representations.
The scheme reproduces the effective stiffness of the
FFT-based solver at the level of the tolerance of the fixed-point iteration.
The full field error maps show that the remaining error stems predominantly from the fitted
geometry rather than from the solver itself.

Within the reachable range, PEPS do not yet outperform the TT format for homogenization problems. The two-dimensional
connectivity pays off against a chain with uniform rank, by a factor of up to six for the Fibres and the Circle.
However, a TT whose ranks adapt to the few critical cuts between the coarse and the fine scales closes this gap again. At the fit tolerance, the PEPS therefore offers no advantage over the best TT. It needs up to $84$ times more memory for the axis-aligned geometries, $1.1$--$3.3$ times more for the Fibres and the Circle and $4$--$8$ times more for the Sphere, and for most solution fields between about the same and $60\,\%$ more. Only at moderate
accuracies of $10^{-2}$--$10^{-3}$ does it need up to $37\,\%$ less memory, which suggests that the optimization
increasingly fails to find the optimal state as the accuracy rises. At the same time, one iteration of the PEPS-based
solver is one to two orders of magnitude slower than the TT-based iteration in two and up to almost four orders in three dimensions, since the contractions of the norm
networks and the local ALS problems dominate the cost. Moreover, the fields inside the solver are not compact. For the Circle at $n = 7$, the strain field requires about $28$ times the memory of the full field. PEPS are thus expressive enough for homogenization problems, but
currently neither more compact than the rank-adaptive TT nor faster. The TT format therefore remains the first choice for quantics representations of homogenization problems, while PEPS are worth considering where moderate accuracies suffice, e.g.\ for preconditioners, initial guesses or coarse estimates of the effective properties.

We trace this gap to the tools that the TT format inherits from its chain structure and that PEPS lack. These are a
construction algorithm with error control, a canonical form at fixed rank and cheap contractions. Further directions
are bond-adaptive PEPS, a direct construction of the geometry instead of its fit, approximate contraction schemes for
larger bond dimensions, sliced and distributed contractions and local problems restricted to a single bond as in recent
full-update iPEPS calculations~\cite{Arora2026}. Since the quantics lattices remain narrow at any resolution, every advance on these tools carries over directly to
homogenization, and the advantage over a chain with uniform rank shown here may then turn into an advantage over the
best TT.

\appendix

\section{Addition of PEPS}
\label{app:peps_addition}

We show that the tensors~\eqref{eq:add_peps_tensors} represent $C=A+B$.
Let $\mathcal{U}_C$ and $\mathcal{L}_C$ denote the configuration spaces of all vertical and horizontal virtual indices
of $C$, i.e.\ every nontrivial bond takes values in $\{1,\ldots,r+r'\}$ and every trivial index the value one; $\mathcal{U}_A,
\mathcal{L}_A$ and $\mathcal{U}_B,\mathcal{L}_B$ are defined analogously with the ranges $\{1,\ldots,r\}$ and
$\{1,\ldots,r'\}$. The contraction of $C$ reads
\begin{align*}
C(\mathbf{i})
=
\sum_{u\in\mathcal{U}_C}\sum_{l\in\mathcal{L}_C}\prod_{p,q} C^{[p,q]}\bigl(i_{p,q};\tilde{\boldsymbol{\alpha}}_{p,q}\bigr).
\end{align*}
The value of every nontrivial bond lies either in the $A$-range $\{1,\ldots,r\}$ or in the $B$-range
$\{r+1,\ldots,r+r'\}$. By~\eqref{eq:add_peps_tensors}, $C^{[p,q]}$ vanishes unless all nontrivial indices of
$\tilde{\boldsymbol{\alpha}}_{p,q}$ lie in the same range, i.e.\ $\tilde{\boldsymbol{\alpha}}_{p,q}\in\mathcal{S}_A^{[p,q]}$
or $\tilde{\boldsymbol{\alpha}}_{p,q}\in\mathcal{S}_B^{[p,q]}$. Two neighboring sites share a bond and hence the same
range; since the lattice is connected, a configuration with a nonzero product has all bonds in the $A$-range or all bonds
in the $B$-range. All mixed configurations contribute zero, and the sum reduces to
\begin{align*}
C(\mathbf{i})
&=
\sum_{u\in\mathcal{U}_A}\sum_{l\in\mathcal{L}_A}\prod_{p,q} A^{[p,q]}\bigl(i_{p,q};\boldsymbol{\alpha}_{p,q}\bigr)\\
&\quad+
\sum_{u'\in\mathcal{U}'_B}\sum_{l'\in\mathcal{L}'_B}\prod_{p,q}
B^{[p,q]}\bigl(i_{p,q};\boldsymbol{\alpha}'_{p,q}-r\boldsymbol{h}_{p,q}\bigr)\\
&=
\sum_{u\in\mathcal{U}_A}\sum_{l\in\mathcal{L}_A}\prod_{p,q} A^{[p,q]}\bigl(i_{p,q};\boldsymbol{\alpha}_{p,q}\bigr)\\
&\quad+
\sum_{u\in\mathcal{U}_B}\sum_{l\in\mathcal{L}_B}\prod_{p,q} B^{[p,q]}\bigl(i_{p,q};\boldsymbol{\alpha}_{p,q}\bigr)\\
&=
A(\mathbf{i})+B(\mathbf{i}),
\end{align*}
where $\mathcal{U}'_B$ and $\mathcal{L}'_B$ denote the configuration spaces of $B$ with every nontrivial index shifted by
$r$; the shift by $r\boldsymbol{h}_{p,q}$ maps them one-to-one onto $\mathcal{U}_B$ and $\mathcal{L}_B$.
Nontrivial bonds of $C$ thus have dimension $r+r'$, while trivial indices keep dimension one. For $r'=r$, a bulk tensor of the two-dimensional lattice
grows by a factor $2^4=16$, compared with a factor $4$ for an inner TT core.
The argument uses only that the lattice is connected and therefore also holds for periodic bonds and for the PEPS
architectures of Section~\ref{sec:peps_homogenization}.

\section{Hardware Configurations}
\label{app:hardware}

All computations were run on dedicated compute nodes of the Beehive cluster at Fraunhofer ITWM; each run used a single
node. The TT- and FFT-based reference computations ran on the CPU nodes of the MPI3 partition
(Table~\ref{tab:hw_cpu}), the PEPS computations on GPU nodes with one NVIDIA A100 80\,GB each
(Table~\ref{tab:hw_gpu}). As for the TT computations, all PEPS computations were performed in double precision
(FP64, complex128 for complex-valued tensors).
All algorithms are implemented in Python~3.11. The tensor networks are handled with quimb~1.13~\cite{gray2018},
with contraction paths from cotengra~0.7~\cite{Gray2021}; dense linear algebra uses NumPy~2.4 and SciPy~1.17, the
gradient-based refinement of the PEPO generation uses JAX~0.6 for automatic differentiation and the
L-BFGS-B implementation of SciPy, and the GPU computations use CuPy~14.0.
\begin{table}[pos=t]
\centering
\caption{CPU node hardware specifications (MPI3 partition).}
\label{tab:hw_cpu}
\small
\begin{tabular}{ll}
\hline
\textbf{Component} & \textbf{Specification} \\
\hline
Cluster & MPI3 \\
Compute nodes & 108 (Dell PowerEdge C6420) \\
CPU & Dual Intel Xeon Gold 6240R \\
CPU cores per node & 48 \\
RAM per node & 384\,GB (8\,GB per core) \\
Storage & 480\,GB SSD \\
Network & 10\,Gbit/s Ethernet, \\
 & HDR100 Infiniband \\
\hline
\end{tabular}
\end{table}

\begin{table}[pos=t]
\centering
\caption{NVIDIA A100 80\,GB PCIe specifications \cite{nvidia21}.}
\label{tab:hw_gpu}
\small
\begin{tabular}{ll}
\hline
\textbf{Component} & \textbf{Specification} \\
\hline
Architecture & Ampere \\
GPU memory & 80\,GB HBM2e \\
Memory bandwidth & 1{,}935\,GB/s \\
Peak performance & 9.7\,TFLOP/s (FP64) \\
 & 19.5\,TFLOP/s (FP32) \\
Tensor core performance & 19.5\,TFLOP/s (FP64) \\
 & 156\,TFLOP/s (TF32) \\
Interconnect & PCIe Gen4 (64\,GB/s) \\
TDP & 300\,W \\
\hline
\end{tabular}
\end{table}

\section{Further Results of the Architecture Study}
\label{app:ranks}

\begin{figure*}[pos=h]
    \centering
    \includegraphics[width=\textwidth]{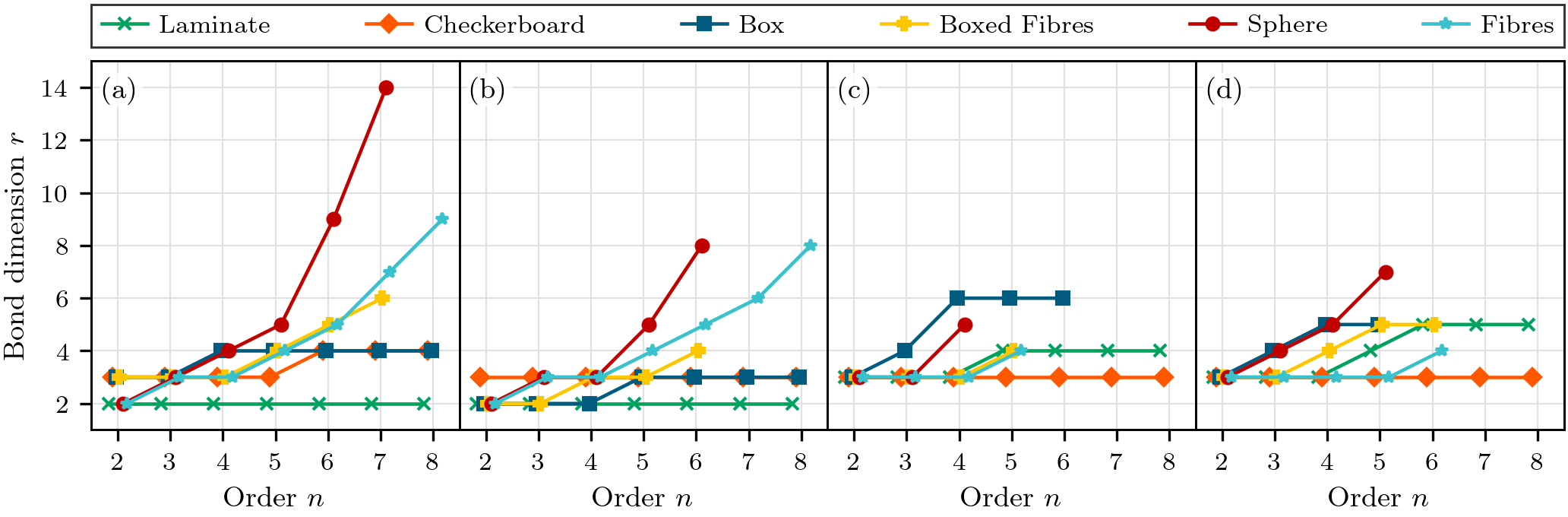}
    \caption{Bond dimension $r$ of the three-dimensional stiffness PEPO over $n$ for the (a) flat, (b) tower,
    (c) cylinder and (d) ring architecture ($\delta_{\mathcal{L}} = 10^{-6}$). Markers are shifted slightly along $n$.}
    \label{fig:app_architecture_rank}
\end{figure*}

Figure~\ref{fig:app_architecture_rank} shows the bond dimensions behind Fig.~\ref{fig:architectures}. For the flat and
tower architectures, the axis-aligned geometries saturate early: the Laminate stays at $r = 2$, the Checkerboard and
the Box at $r = 3$--$4$. For the Sphere and the Fibres, $r$ keeps growing with $n$, up to $r = 9$ (flat) and $r = 8$ (tower) for the Fibres
at $n = 8$ and $r = 14$ for the flat Sphere at $n = 7$, for which the tower fit did not reach the tolerance. The cylinder and ring architectures need bond dimensions of a similar size, but distribute them
over more bonds per core, which explains their higher memory in Fig.~\ref{fig:architectures}.

\begin{figure}[pos=h]
    \centering
    \includegraphics[width=\linewidth]{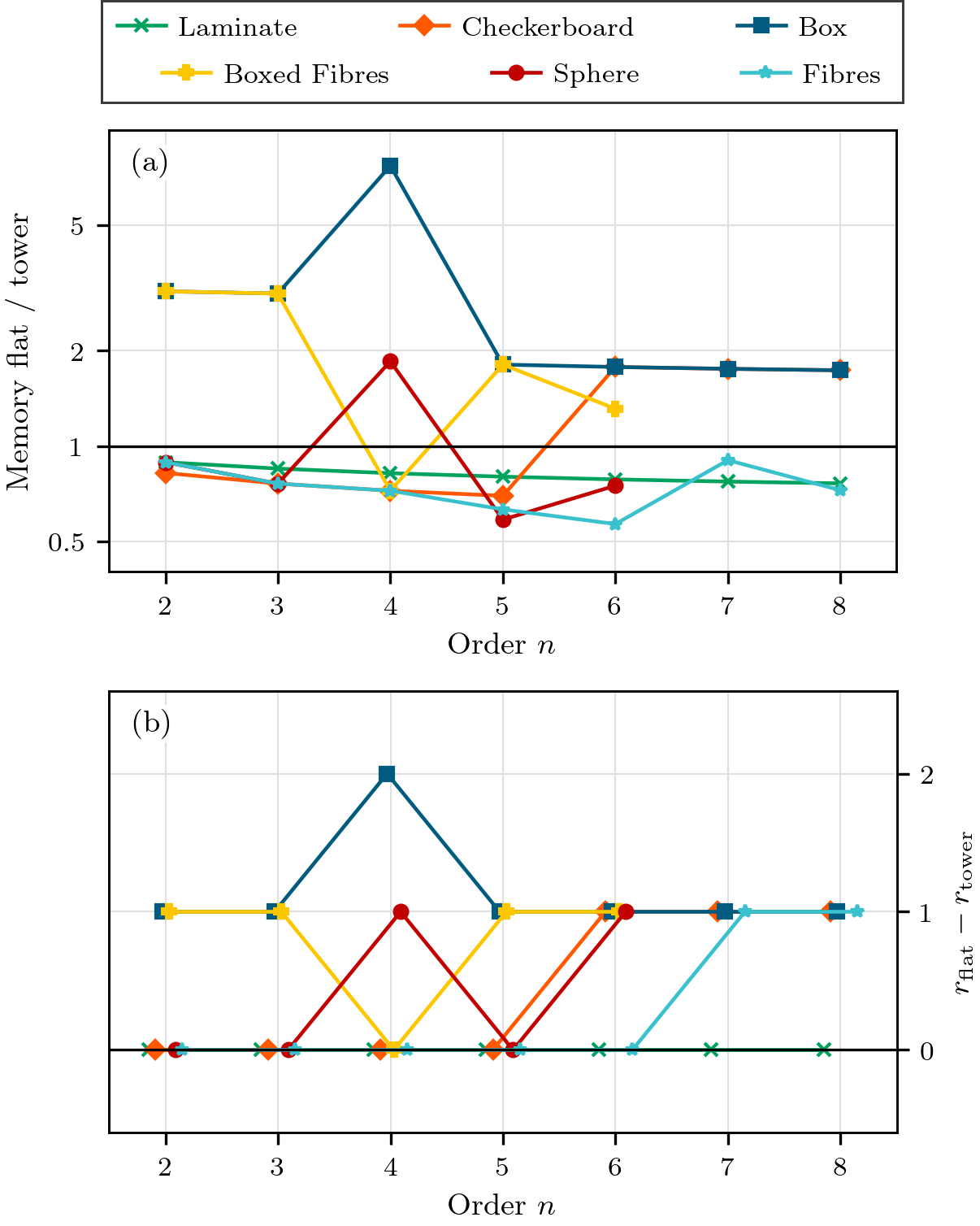}
    \caption{Flat against tower architecture for the three-dimensional stiffness PEPO at
    $\delta_{\mathcal{L}} = 10^{-6}$: (a) memory quotient flat / tower and (b) difference of the bond dimensions over
    the discretization order $n$, per geometry. Smallest fit per case over all available fits; markers in (b) are
    shifted slightly along $n$.}
    \label{fig:app_flat_tower}
\end{figure}

Figure~\ref{fig:app_flat_tower} compares the flat and the tower architecture directly. At the same bond dimension the
flat PEPO has $0.57$--$0.89$ times the parameters of the tower, since it has fewer bonds per core. The memory quotient
at $\delta_{\mathcal{L}} = 10^{-6}$ is therefore below one whenever both reach the tolerance with the same $r$, which
holds for the Laminate at all orders and for the Sphere and the Fibres at most orders. Where the flat architecture needs
one more bond dimension, the quotient rises to $1.3$--$1.9$ from $n = 4$ on and to about $3$ for the Box and the Boxed
Fibres at $n = 2$ and $3$. For the Sphere at $n = 6$ and the Fibres at $n = 7$ and $8$, it stays below one even then.
Over all geometries and orders the bond dimensions differ by at most one, except for the Box at $n = 4$, where the flat
PEPO needs two more and $7.7$ times the memory. Flat and tower are thus of comparable expressivity.

\section{Absolute Memory of the Geometry Representations}
\label{app:geometry_abs}

\begin{figure*}[pos=t]
    \centering
    \includegraphics[width=\textwidth]{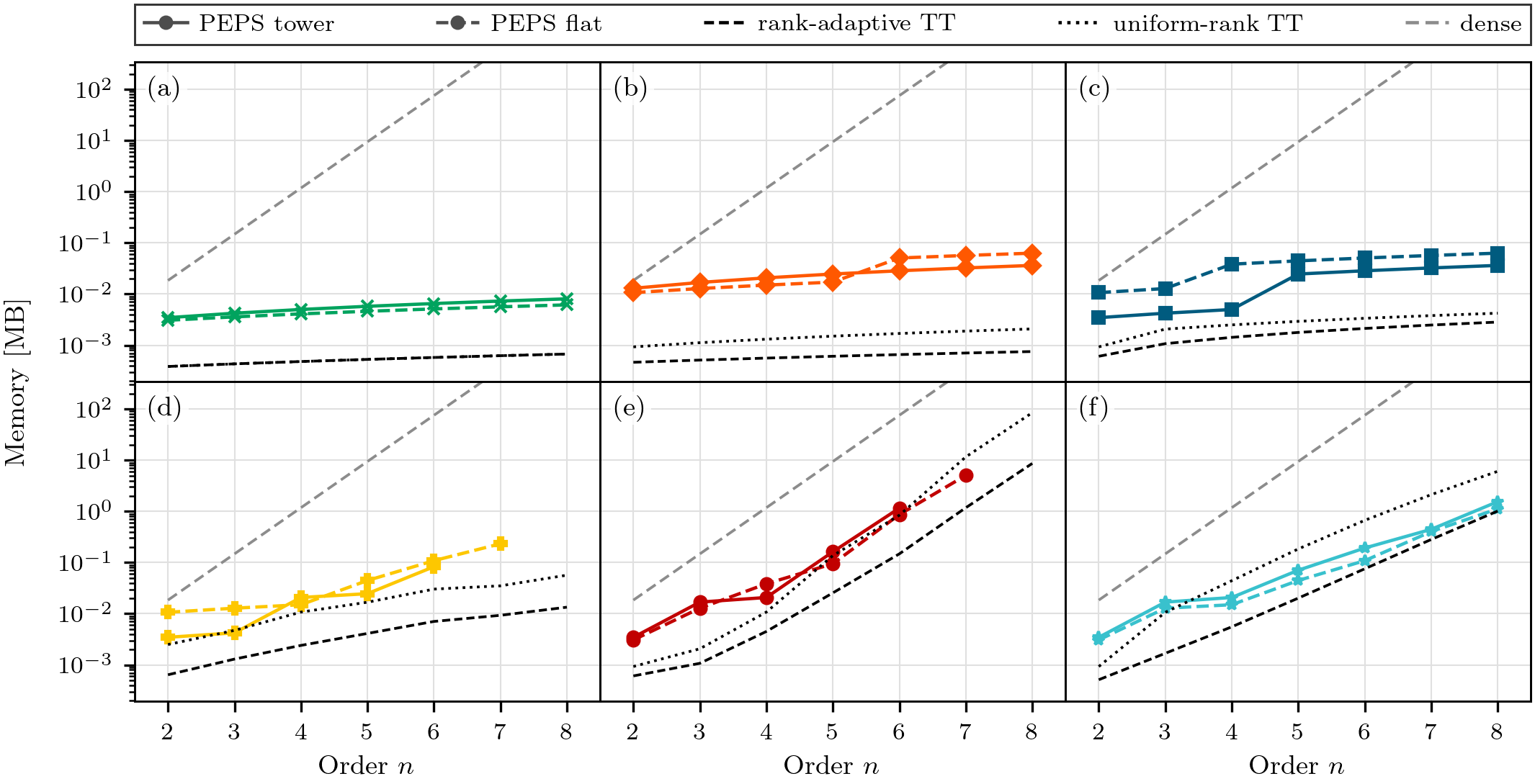}
    \caption{Memory of the three-dimensional stiffness field for (a) Laminate, (b) Checkerboard, (c) Box, (d) Boxed Fibres, (e) Sphere and (f) Fibres: PEPO with tower (solid) and flat architecture (dashed), rank-adaptive TT (black dashed), uniform-rank TT (black dotted) and the dense tensor (gray). Tolerance $10^{-6}$.}
    \label{fig:geometry_expressivity}
\end{figure*}

\begin{figure*}[pos=t]
    \centering
    \includegraphics[width=\textwidth]{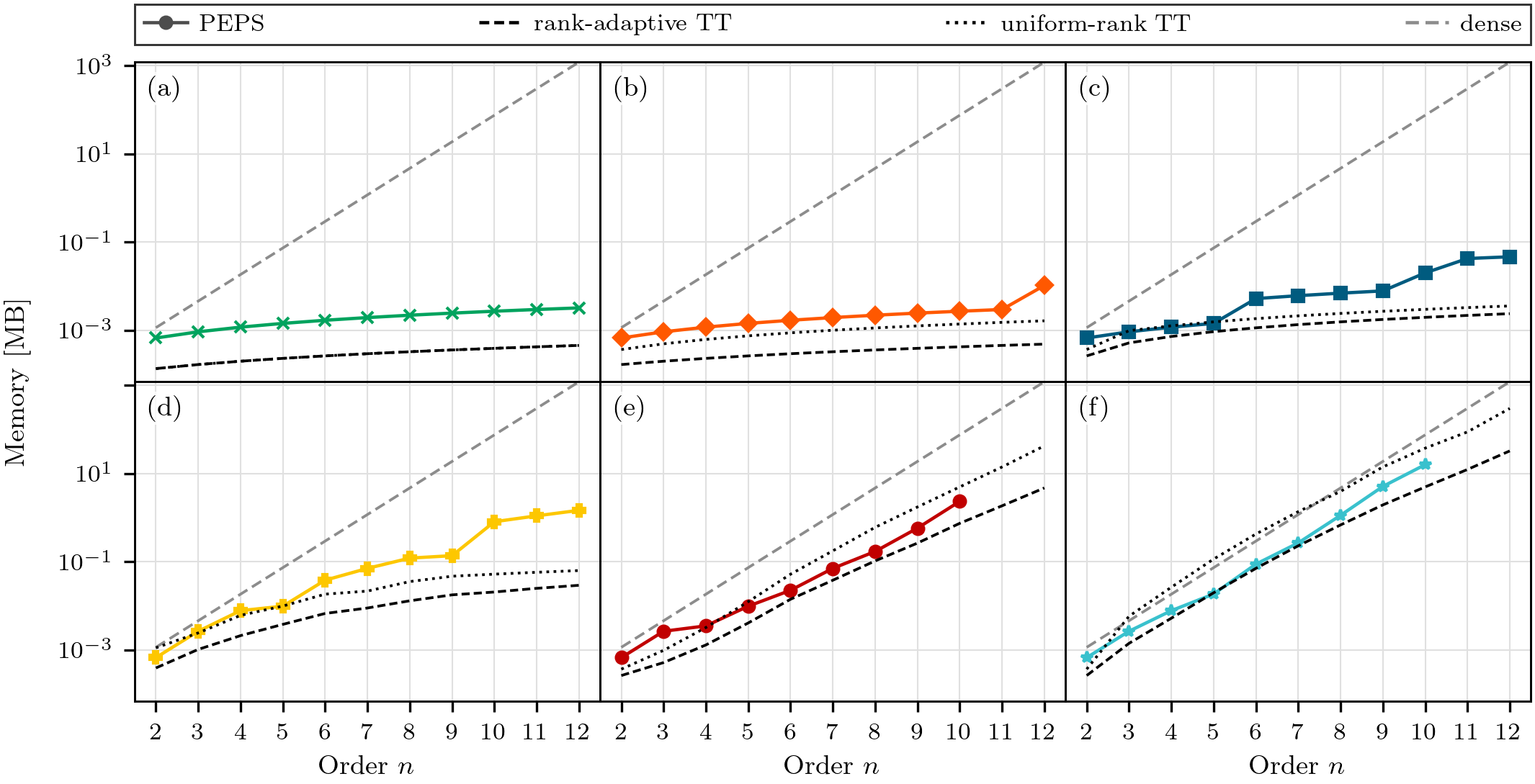}
    \caption{Memory of the two-dimensional stiffness field over the discretization order $n$ for (a) Laminate, (b) Checkerboard, (c) Box, (d) Boxed Fibres, (e) Circle and (f) Fibres: PEPO (colored), rank-adaptive TT (black dashed), uniform-rank TT (black dotted) and the dense tensor (gray). Tolerance $10^{-6}$.}
    \label{fig:geometry_2D}
\end{figure*}

Figures~\ref{fig:geometry_expressivity} and~\ref{fig:geometry_2D} show the absolute memories behind the ratios of
Fig.~\ref{fig:architectures_main} for all six geometries in three and two dimensions.

\section{Generation of the Stiffness PEPO}
\label{app:peps_generation}

\begin{figure*}[pos=h]
    \centering
    \includegraphics[width=\textwidth]{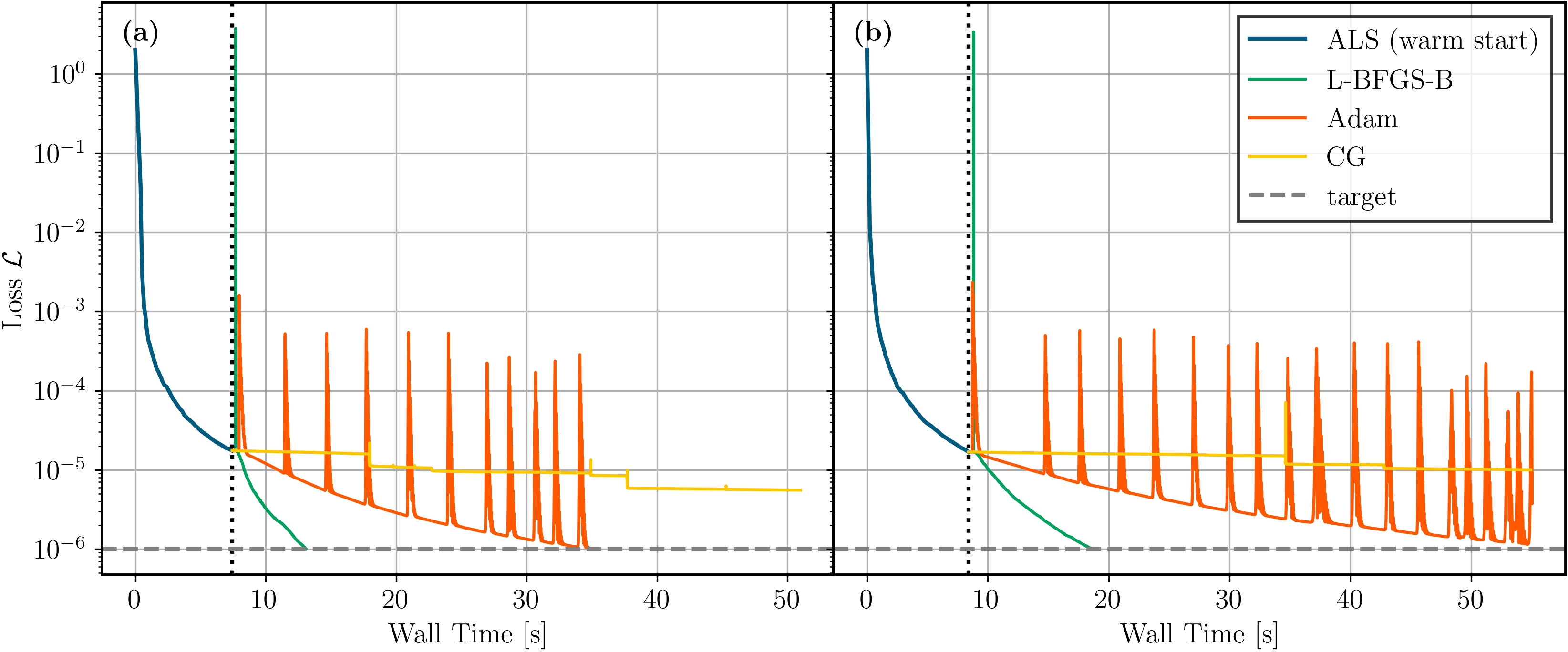}
    \caption{Choice of the optimizer for the generation of the stiffness PEPO: loss over wall time for (a) Box and
    (b) Sphere (3D, $n = 3$, $r = 3$, target $10^{-6}$). All runs share the same ALS warm start; at the handoff (dotted line)
    the fit continues with L-BFGS-B, Adam, CG or further ALS sweeps.}
    \label{fig:app_optimizer}
\end{figure*}

\begin{figure*}[pos=h]
    \centering
    \includegraphics[width=\textwidth]{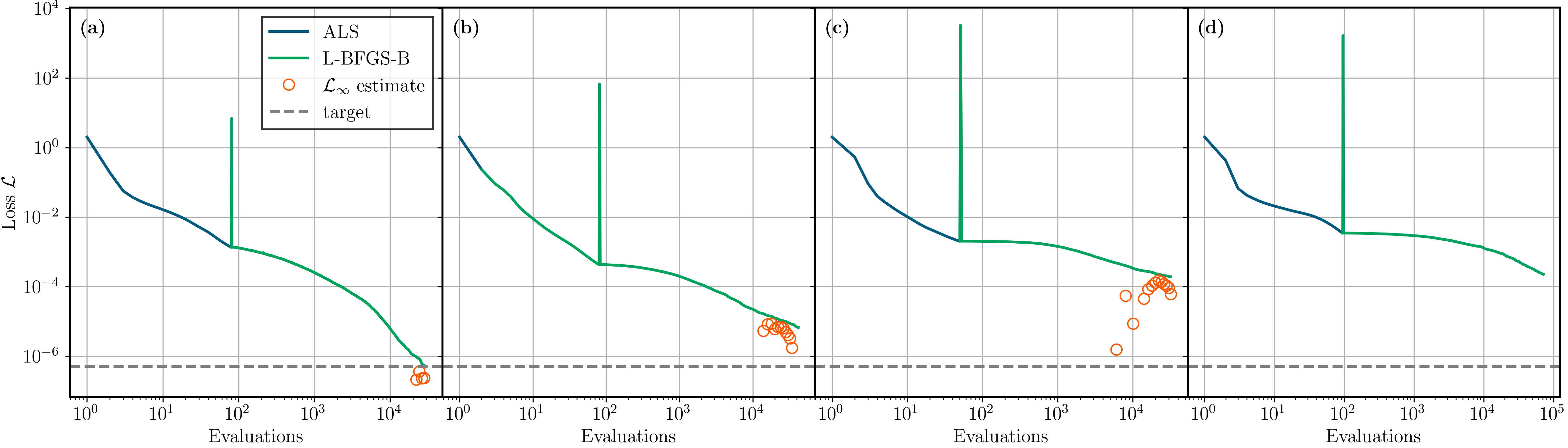}
    \caption{Representative loss curves of the PEPO generation (ALS warm start + gradient stage) with the Aitken estimate of
    the loss floor: (a) target reached, (b) staircase decay, (c) floor above the target, (d) slow algebraic decay.}
    \label{fig:app_loss_curves}
\end{figure*}

Table~\ref{tab:peps_generation} lists the parameters of Algorithm~\ref{alg:peps_generation}. The ALS stage stops as soon
as the loss decreases by less than $5\,\%$ over three consecutive sweeps. The L-BFGS-B stage uses tolerances that are
small enough never to trigger before the target is reached, so that it is terminated by the target, by the asymptotic
loss estimate of Eq.~\eqref{eq:aitken_floor} or by the time budget. Figure~\ref{fig:app_optimizer} motivates the
combination of both stages: all runs start from the same ALS warm start, and the figure compares how fast the
different continuations reduce the loss. Figure~\ref{fig:app_loss_curves} shows the typical shapes of the loss curves and
the corresponding behavior of the Aitken estimate.
Starting from the same ALS warm start, L-BFGS-B reaches the
target of $10^{-6}$ after $6$--$10$\,s, whereas Adam needs about $27$\,s in one case and does not reach the target within
$46$\,s after the handoff in the other, and the nonlinear CG stagnates at $5\cdot10^{-6}$--$10^{-5}$.

\begin{table*}[pos=t]
    \centering
    \caption{Parameters of the optimization-based PEPO generation (Algorithm~\ref{alg:peps_generation}).}
    \label{tab:peps_generation}
    \begin{tabular}{llr}
        \toprule
        Stage & Parameter & Value \\
        \midrule
        ALS
            & Plateau criterion: relative decrease of $\mathcal{L}$ over the window & $< 5\,\%$ \\
            & Plateau window & 3 sweeps \\
            & Maximum number of sweeps & 1000 \\
            & Maximum run time & 3\,h \\
        \midrule
        L-BFGS-B
            & Projected-gradient tolerance (\texttt{gtol}) & $10^{-14}$ \\
            & Relative loss-change tolerance (\texttt{ftol}) & $10^{-15}$ \\
        \midrule
        Asymptotic loss
            & Check interval & 2000 evaluations \\
            & First check after & 2000 evaluations \\
            & Stop if $\mathcal{L}_\infty > \text{factor}\cdot\delta_{\mathcal{L}}$; factor & 10 \\
            & Consecutive confirmations & 5 \\
        \midrule
        Time extrapolation
            & Window & 2000 evaluations \\
            & Consecutive confirmations & 5 \\
            & Time budget per bond dimension & 24\,h \\
        \midrule
        Bond-dimension search
            & Initial bond dimension (coarsest level, $n = 2$) & 2 \\
            & Increment & 1 \\
        \bottomrule
    \end{tabular}
\end{table*}

\clearpage

\section*{Declaration of competing interest}
The authors declare that they have no known competing financial interests or personal relationships that could have appeared to influence the work reported in this paper.

\section*{Data availability}
The data and source code supporting the findings of this study are available from the corresponding author upon reasonable request. Public release is currently restricted by institutional intellectual property regulations.

\section*{Declaration of generative AI and AI-assisted technologies in the manuscript preparation process}
The authors used Claude (Anthropic) and ChatGPT (OpenAI) to assist with manuscript editing. The authors reviewed the final text and take full responsibility for its content.

\section*{Acknowledgment}
S.H.H., M.K. and N.R.G. gratefully acknowledge funding from the German National High Performance Computing (NHR) association for the Center NHR South-West.

\bibliographystyle{model1-num-names}

\bibliography{02_main}

\end{document}